\documentclass[aps,pre,amsmath,amssymb,superscriptaddress]{revtex4-2}
\usepackage{amsmath}
\usepackage{amssymb}
\usepackage{mathtools}
\usepackage{bm}
\usepackage{booktabs}
\usepackage{hyperref}
\usepackage{xcolor}
\usepackage{graphicx}
\usepackage{float}
\newcommand{\vect}[1]{\mathbf{#1}}
\newcommand{\expect}[1]{\langle#1\rangle}
\newcommand{\Deff}{D_{\text{eff}}}

\begin{document}
	\title{Dynamical classification of active Brownian particles with self-induced shear thinning: rheometer-anchored experimental tests}
	\author{Yi He}
	\affiliation{West Yunnan University of Applied Sciences, Dali, Yunnan 671006, China}
	\date{\today}
\begin{abstract}
	A swimmer in a complex fluid usually responds to a rheology imposed by its
	environment. Here we model the opposite scenario---an active Brownian particle
	whose own motion shear-thins the surrounding power-law fluid and thereby feeds
	back on its mobility, $\mu(v)=\mu_0[1+\alpha(v/v_0)^\beta]$. The single feedback
	exponent $\beta$ organizes the steady-state dynamics: for $\beta<1$ a unique
	stable state exists at any feedback strength $\alpha$; for $\beta>1$ a
	saddle-node bifurcation annihilates it beyond an exact critical strength
	$\alpha_c(\beta)$; at $\beta=1$ the state terminates in a pole at $\alpha=1$.
	Exactly solvable representatives $\beta=1/2$, $1$, and $2$ (the first realized
	by common shear-thinning fluids) yield closed-form steady states, perturbation
	expansions, and critical scaling laws. High-shear rheological saturation
	regularizes the model: the $\beta=2$ bifurcation---and the bistability and
	hysteresis it implies---survives if and only if $v_{\text{sat}}\geq
	3\sqrt{3}\,v_0$, while the $\beta=1$ pole rounds into a smooth crossover,
	completing a three-regime phase diagram with exact critical points. Simulations
	confirm the closed forms to within $1.75\%$ and reproduce the hysteresis loop
	and critical slowing down. Existing constant-force transport data---settling in xanthan-gum solutions and magnetophoretic drag in $\lambda$-DNA solutions---are already consistent with
	the predicted mobility feedback in the $\beta<1$ regime; we further propose
	three rheometer-anchored experimental tests whose scaling exponents are locked
	to independently measured flow behavior indices rather than fitted.
	The framework treats rheology as an internal degree of freedom of the active particle and offers a minimal mechanism for the swimming and diffusion enhancement observed in polymer solutions.
\end{abstract}
\maketitle
\section{Introduction}\label{sec:intro}
The Active Brownian Particle (ABP) is a canonical model for describing self-propelled micro- and nanoscale systems. In the overdamped limit, its motion is governed jointly by self-propulsion drift and rotational diffusion. Under the Newtonian fluid assumption, the long-time effective diffusion coefficient of the standard ABP model takes the closed form
\begin{equation}\label{eq:standard_Deff}
	\Deff^{(0)} = D_t + \frac{v_0^2}{2D_r},
\end{equation}
where $D_t$ is the thermal translational diffusion coefficient, $D_r$ is the rotational diffusion coefficient, and $v_0\equiv\mu_0 F_0$ is the self-propulsion speed in the Newtonian limit (zero feedback), with $\mu_0$ the bare mobility and $F_0$ the constant self-propulsion force.
This result has been verified in a wide range of experimental systems including artificial microswimmers, bacterial populations, and active colloids, and serves as a benchmark in the statistical physics of active matter~\cite{bechinger2016active,romanczuk2012active,howse2007selfmotile}.

This benchmark framework has direct applications in biomedical and engineering scenarios: bacterial motility is markedly altered in polymeric fluids~\cite{martinez2014flagellated,patteson2015running}; theoretical work shows that propulsion in viscoelastic fluids such as mucus differs qualitatively from that in Newtonian fluids~\cite{lauga2007propulsion}. The diffusion of active colloids in viscoelastic fluids is a key aspect of transport control in soft matter~\cite{gomez-solano2016dynamics}, making it essential to understand the transport limits of active particles in complex media. However, active particles in real biological and engineering environments are mostly immersed in complex non-Newtonian fluids, such as polymer solutions, wormlike micelles, biological cytoplasm, and granular media. When an active particle moves through such a fluid, its own motion reshapes its
surroundings (through self-generated fields, as in
auto-chemotaxis~\cite{saha2014clusters}, or through the shear imposed on a
structured fluid~\cite{qu2020effects}), and the reshaped medium feeds
back on the propulsion, forming a self-feedback dynamical loop.
This physical picture has received direct experimental support: bacteria exhibit swimming and diffusion enhancement in polymer solutions~\cite{martinez2014flagellated,patteson2015running};
self-propelled colloids show memory-induced motility transitions in viscoelastic fluids~\cite{gomez-solano2016dynamics,narinder2018memoryinduced}; in particular, by quantitatively separating the independent contributions of shear-thinning and viscoelasticity, Qu and Breuer found that self-induced shear-thinning dominates swimming enhancement at high propulsion speeds~\cite{qu2020effects}.
Existing treatments either prescribe an exogenous speed-dependent friction without a rheological feedback loop~\cite{lindner2007diffusion,lindner2008diffusion,lindner2010diffusion,lindner2008diffusiona,lindner2008critical}, or capture power-law memory of the relaxation modulus in viscoelastic media, where the mobility carries no state dependence and no bifurcations arise~\cite{quevedo2026active}. Here the power law instead governs the instantaneous shear-rate--viscosity feedback, closing a Markovian self-consistent loop whose strong-feedback branch terminates in a saddle-node bifurcation (a point-by-point comparison is given in SM Sec.~S1.3).

Theoretical treatments divide into two broad classes. In the first, the rheology is imposed: the constitutive law is a property of the bathing fluid, fixed independently of the swimmer---model squirmers in shear-thinning fluids~\cite{datt2015squirming,nganguia2017efficiency,pietrzyk2019local}, model swimmers in viscoelastic media~\cite{lauga2007propulsion,spagnolie2013locomotion}, swimming sheets in generalized Newtonian fluids~\cite{taylor1951analysis,velez-cordero2013waving,hewitt2017taylors,montenegrojohnson2017fake}, and the dynamics of active particles in power-law fluids~\cite{datt2018dynamics}. Such models tell us how a swimmer fares in a fluid it cannot change. In the second, the rheology is self-generated: the swimmer's own motion produces the response that acts back on it---the scenario probed by the experiments recalled above~\cite{arratia2022life}, so far treated case by case. The second class is the subject of this paper: when the feedback loop admits a steady state, and how that state fails.

Our main results are as follows. (i)~We construct a self-induced shear-thinning ABP model from the Ostwald--de Waele power-law constitutive relation, present a classification of its steady-state dynamics that depends only on the mobility-feedback exponent $\beta$, and prove that $\beta=1$ separates the weak- and strong-feedback regimes: for $\beta<1$ a unique stable steady state exists at any feedback strength $\alpha$, while for all $\beta>1$ a saddle-node bifurcation annihilates the steady state beyond the exact critical strength $\alpha_c(\beta)=(\beta-1)^{\beta-1}/\beta^\beta$ (proofs in SM Sec.~S2.1). (ii)~We select $\beta=1/2$, $\beta=1$, and $\beta=2$ as exactly solvable representatives of the three regimes, and derive closed-form solutions, perturbation expansions, and critical scaling laws. (iii)~We regularize the model with high-shear rheological saturation: the $\beta=2$ bifurcation survives precisely when $v_{\text{sat}}\geq3\sqrt{3}\,v_0$, the $\beta=1$ pole gives way to a smooth crossover, and the resulting three-regime phase diagram has parametrized critical points. (iv)~We propose three rheometer-anchored experimental tests, from diffusion-enhancement scaling to phase-diagram sweeps. In addition, quasi-steady simulations confirm dynamical accessibility of the analytical steady states (convergence to within $5.7\times10^{-11}$), together with the predicted branch selection and critical slowing down (SM Sec.~S4.4).

\section{Model: Self-Induced Shear-Thinning Mobility}\label{sec:model}
\subsection{Langevin Equation and Definition of Effective Diffusion}
We consider a single active Brownian particle in two-dimensional free space with position vector $\vect{r}=(x,y)$, overdamped dynamics, and a constant propulsion force. Its self-propulsion direction is described by the unit vector $\hat{\vect{n}}(\theta)=(\cos\theta,\sin\theta)$, where $\theta$ is the azimuthal angle driven by rotational diffusion.
\begin{align}
	\dot{\vect{r}} &= \mu(v)\,F_0\,\hat{\vect{n}}(\theta) + \sqrt{2D_t}\,\boldsymbol{\xi}(t), \label{eq:langevin_r}\\
	\dot{\theta} &= \sqrt{2D_r}\,\eta(t). \label{eq:langevin_theta}
\end{align}
Here $F_0$ is the constant self-propulsion force, $v_0\equiv\mu_0 F_0$ is the self-propulsion speed in the Newtonian limit (zero feedback), $D_t$ is the thermal translational diffusion coefficient, and $D_r$ is the rotational diffusion coefficient.
The noises $\boldsymbol{\xi}(t)$ and $\eta(t)$ are independent Gaussian white noises, and $\expect{\cdot}$ denotes the ensemble average. The solvent and the macromolecular rheological network constitute two heat baths with well-separated time scales: the solvent bath provides additive thermal noise satisfying the fluctuation-dissipation relation, while the slow rheological bath enters the dynamics only through the speed-dependent mobility $\mu(v)$. The noise is therefore additive, and the Itô and Stratonovich conventions coincide.
In this work, $v$ denotes the steady-state drift speed in the zero-thermal-noise limit, satisfying the self-consistent balance equation $v = \mu(v) F_0$; for given model parameters, both $v$ and $\mu(v)$ are constants and do not fluctuate along particle trajectories. In the weak-thermal-noise approximation, the instantaneous speed fluctuates only weakly around $v$. The full solution of this equation, the existence of steady states, and the bifurcation analysis are presented in Section~\ref{sec:universal_classification}.
With the initial condition $\vect{r}(0)=\vect{0}$, the effective diffusion coefficient is defined as the linear growth coefficient of the long-time mean-square displacement:
\begin{equation}\label{eq:Deff_def}
	\Deff = \lim_{t\to\infty}\frac{\expect{r^2(t)}}{4t}.
\end{equation}
The factor of 4 follows from summing the independent contributions of the two spatial directions. This long-time limit definition holds for any Péclet number. We restrict our analysis to the activity-dominated regime $\text{Pe}\gg1$, where thermal noise acts only as a weak perturbation.
\subsection{Physical Origin of the Speed-Dependent Mobility}
The speed-dependent mobility in this work is not an a priori assumption, but an effective result of the self-consistent interaction between active particles and power-law fluids.
\subsubsection{Constitutive Relation of Power-Law Fluids}
We adopt the Ostwald--de Waele power-law model widely used in rheology, whose shear stress $\tau$ and shear rate $\dot{\gamma}$ obey the constitutive equation
\begin{equation}\label{eq:power_law_constitutive}
	\tau = K \dot{\gamma}^n,
\end{equation}
where $K$ is the consistency coefficient (units: $\text{Pa}\cdot\text{s}^{n}$), an intrinsic material parameter of the fluid, and $n$ is the dimensionless flow behavior index. For $n<1$, the apparent viscosity decreases with increasing shear rate (shear-thinning fluids); for $n=1$, the model reduces to a Newtonian fluid with constant viscosity $K=\eta_0$; for $n>1$, it describes shear-thickening fluids.
This pure power-law constitutive relation describes the rheological response only in the intermediate shear-rate range. At very low shear rates, the fluid exhibits a zero-shear viscosity plateau at $\eta_0$, which corresponds to the baseline constant term of the mobility introduced later.
The apparent viscosity is defined as the ratio of shear stress to shear rate:
\begin{equation}\label{eq:eta_def}
	\eta(\dot{\gamma}) = \frac{\tau}{\dot{\gamma}} = K \dot{\gamma}^{n-1}.
\end{equation}
\subsubsection{Local Shear Rate and Effective-Viscosity Approximation}
Under low-Reynolds-number conditions ($\text{Re}\ll1$), a self-propelled spherical particle moving through a fluid induces a decaying viscous flow field in its vicinity.
The local shear rate is strongest near the particle surface, and its characteristic value obeys the scaling relation
\begin{equation}\label{eq:shear_scaling}
	\dot{\gamma} = C_\gamma \cdot \frac{v}{a},
\end{equation}
where $a$ is the particle radius, $v$ is the particle drift speed relative to the fluid, and $C_\gamma$ is a dimensionless prefactor of order unity determined by the particle's propulsion mechanism and flow-field details. 
Full-flow-field hydrodynamic calculations show that the effect of shear-thinning on swimming speed depends on details of the propulsion gait~\cite{datt2015squirming,pietrzyk2019local}; such gait-dependence is not addressed within the coarse-grained framework of this work.
Under the effective-viscosity approximation, drag is dominated by the near-field fluid layer, so the apparent viscosity is set by the local shear rate induced by the particle's own motion:
\begin{equation}\label{eq:eta_eff_def}
	\eta_{\text{eff}} = \eta\left(\dot{\gamma} \sim \frac{v}{a}\right).
\end{equation}
The resulting scalar mobility is valid for externally driven or drag-dominated transport (SM Sec.~S1.2).
Substituting Eq.~\eqref{eq:shear_scaling} into the apparent-viscosity expression~\eqref{eq:eta_def} yields the speed-dependent effective viscosity defined in Eq.~\eqref{eq:eta_eff_def}:
\begin{equation}\label{eq:eta_v}
	\eta(v) = K C_\gamma^{n-1} \left( \frac{v}{a} \right)^{n-1}.
\end{equation}
\subsubsection{Derivation and Validity Conditions of the Effective Scalar Mobility}\label{subsec:mobility_approx}
We adopt the \emph{effective scalar mobility approximation}: non-Newtonian effects are mapped to changes in the local viscosity, and the mobility is still defined through the linear Stokes relation. Since the Stokes mobility is inversely proportional to the viscosity, $\mu(v)\propto\eta(v)^{-1}\propto v^{\,1-n}$, the mobility power-law exponent is
\begin{equation*}
	\beta = 1-n.
\end{equation*}

As $v\to0$, real fluids exhibit a zero-shear viscosity plateau $\eta_0$, corresponding to the bare mobility
\begin{equation*}
	\mu_0 = \frac{1}{6\pi \eta_0 a}.
\end{equation*}
$\mu_0$ is the standard particle mobility in the Newtonian fluid limit. The full mobility takes the form
\begin{equation}\label{eq:mobility}
	\mu(v) = \mu_0\left[1 + \alpha\left(\frac{v}{v_0}\right)^\beta\right], \qquad \beta>0,
\end{equation}
the simplest interpolation between the zero-shear mobility and its power-law enhancement, where $\alpha$ is given by
\begin{equation}\label{eq:alpha_explicit}
	\alpha = \frac{\eta_0}{K C_\gamma^{n-1}} \left( \frac{v_0}{a} \right)^{1-n} - 1.
\end{equation}
Here $\alpha$ is the dimensionless nonlinearity strength parameter; physically, it represents the ratio of the shear-thinning-induced mobility increment to the bare mobility when the particle speed equals $v_0$. The full derivation from the rheological constitutive relation is given in SM Sec.~S1.1.

Equation \eqref{eq:mobility} is formally identical to conventional phenomenological models, but here it is obtained rather than assumed.
\subsubsection{Physical Correspondence and Explicit Conversion of Parameters}\label{sec:param_mapping}
All model parameters except the shear scaling factor $C_\gamma$ can be measured independently in experiments. $C_\gamma$ affects only the absolute calibration and amplitude of $\alpha$, not the scaling exponents, bifurcation criteria, or qualitative structure. The explicit correspondence between model parameters and physical quantities is as follows:
\begin{itemize}
	\item$\mu_0$: zero-shear bare mobility, determined by the zero-shear viscosity $\eta_0$ and particle radius $a$ via Stokes' formula, $\mu_0 = 1/(6\pi\eta_0 a)$;
	\item$\beta$: mobility power-law exponent, satisfying $\beta=1-n$ and measurable with a rheometer;
	\item$\alpha$: dimensionless nonlinearity strength, given explicitly in Eq.~\eqref{eq:alpha_explicit};
	\item$v_0$: Newtonian-limit self-propulsion speed, $v_0\equiv\mu_0 F_0$, directly measurable by microscopic observation.
\end{itemize}
$\alpha>0$ if and only if the fluid is shear-thinning ($n<1$); in the Newtonian fluid limit $n=1$, $\alpha=0$, the mobility reduces to the constant $\mu_0$, and no self-feedback effect exists. The $O(1)$ uncertainty in $C_\gamma$ propagates to $\alpha$ via $C_\gamma^{n-1}$, introducing an $O(1)$ systematic uncertainty in $\alpha$ for typical fluids with $n\approx0.5$, but leaving the scaling laws and bifurcation criteria qualitatively unaffected.

\subsection{Nondimensionalization}\label{sec:nondim}
We first define the core dimensionless speed
\begin{equation}\label{eq:nondim_x}
	x \equiv \frac{v}{v_0},
\end{equation}
where $x$ is the dimensionless steady-state drift speed, which serves as the central variable of the subsequent classification analysis.
The Péclet number is defined as
\begin{equation}\label{eq:Pe_def}
	\text{Pe} = \frac{v_0}{\sqrt{D_t D_r}}.
\end{equation}
In the activity-dominated regime $\text{Pe}\gg1$, the rheological state follows the time-averaged speed adiabatically, so the steady-state drift speed satisfies the self-consistency relation $v=\mu(v)F_0$. The classification and bifurcation analysis involve only the active contribution and are independent of $\text{Pe}$, which appears only as the validity condition of the adiabatic closure. The main symbols and conventions used throughout the paper are summarized in Table~\ref{tab:notation}.

\begin{table}[!htb]
	\caption{List of main symbols and conventions.}\label{tab:notation}
	\begin{ruledtabular}
		\begin{tabular}{p{0.30\columnwidth}p{0.64\columnwidth}}
			\textbf{Symbol} & \textbf{Meaning} \\
			\colrule
			$\mu_0,\,F_0,\,v_0\equiv\mu_0F_0$ & Zero-shear bare mobility, constant self-propulsion force, Newtonian-limit self-propulsion speed \\
			$D_r,\,D_t$ & Rotational diffusion coefficient, thermal translational diffusion coefficient \\
			$\tau_\text{rh}$ & Rheological relaxation time of the macromolecular network \\
			$\text{Pe}=v_0/\sqrt{D_tD_r}$ & P\'eclet number; activity-dominated condition $\text{Pe}\gg1$ \\
			$x=v/v_0$ (Sec.~\ref{sec:universal_classification}), $s=v/v_{\text{sat}}$ (Sec.~\ref{sec:regularization}) & Dimensionless speed (classification and regularization sets, respectively) \\
			$\alpha,\,\beta$ & Nonlinearity strength, mobility-feedback exponent \\
			$v_{\text{sat}},\,h=v_0/v_{\text{sat}},\,\alpha^*=\alpha h^{1-\beta}$ & Rheological saturation characteristic speed (Sec.~\ref{sec:regularization}); saturation strength; dimensionless nonlinearity strength of the regularization set \\
			Frozen-mobility / quasi-steady protocols & Numerical verification schemes (SM Secs.~S3.1 and S4.4) \\
		\end{tabular}
	\end{ruledtabular}
\end{table}

\section{\texorpdfstring{Classification of the Steady-State Dynamics: The $\beta=1$ Boundary}{Classification of the Steady-State Dynamics: The β=1 Boundary}}\label{sec:universal_classification}
The classification below depends only on two properties of $\mu(v)$: monotonic increase with speed, and a change of convexity at $\beta=1$. The detailed effective-viscosity prefactor enters only as a rescaling of $\alpha$ (SM Sec.~S1.2). All conclusions are independent of the specific value of $\beta$ within the class of monotonically increasing power-law mobilities and are thus universal.
\subsection{General Steady-State Equation and Functional Properties}
In the zero-thermal-noise limit, the steady-state drift speed satisfies the self-consistency relation $v = \mu(v) F_0$.

Introducing the dimensionless speed $x = v / v_0$ (where $v_0=\mu_0F_0$) and substituting into the mobility expression \eqref{eq:mobility} yields the dimensionless steady-state equation:
\begin{equation}\label{eq:universal_steady}
	x = 1 + \alpha \, x^\beta, \quad x>0.
\end{equation}

We define the fixed-point deviation function:
\begin{equation}\label{eq:f_universal}
	f(x) = \alpha \, x^\beta + 1 - x,
\end{equation}

The steady-state solutions are then equivalent to the positive real roots of the equation $f(x)=0$.

The number of solutions, their stability, and the bifurcation behavior are entirely determined by the geometric properties of $f(x)$.

Taking the first and second derivatives of $f(x)$:
\begin{align}
	f'(x) &= \alpha \beta \, x^{\beta-1} - 1, \label{eq:f_prime_universal} \\
	f''(x) &= \alpha \beta (\beta-1) \, x^{\beta-2}. \label{eq:f_double_prime_universal}
\end{align}

Since $x>0$, $\alpha>0$, and $\beta>0$, the sign of the second derivative $f''(x)$ is determined entirely by $\beta-1$:
\begin{itemize}
	\item For $0<\beta<1$, $\beta-1<0$, so $f''(x)<0$ and $f(x)$ is a strictly concave function (curving downward);
	\item For $\beta=1$, $f''(x)=0$ and $f(x)$ reduces to a linear function;
	\item For $\beta>1$, $\beta-1>0$, so $f''(x)>0$ and $f(x)$ is a strictly convex function (curving upward).
\end{itemize}

Whether the function is convex or concave reverses at $\beta=1$, which is the mathematical origin of the dynamical classification.

\subsection{\texorpdfstring{Weak-Feedback Regime ($0<\beta\leq1$): Existence and Uniqueness of Solutions (Restricted to $\alpha<1$ for $\beta=1$)}{Weak-Feedback Regime (0<β≤1): Existence and Uniqueness of Solutions (Restricted to α<1 for β=1)}}
\subsubsection{\texorpdfstring{Case $0<\beta<1$}{Case 0<β<1}}
For $0<\beta<1$, $f(x)$ is strictly concave and its first derivative $f'(x)$ is strictly decreasing in $x$.
Combined with the boundary behavior, we find:
\begin{itemize}
  \item As $x\to0^+$, $x^{\beta-1}=1/x^{1-\beta}\to+\infty$, so $f'(x)\to+\infty$;
  \item As $x\to+\infty$, $x^{\beta-1}\to0$, so $f'(x)\to-1<0$.
\end{itemize}
Hence there exists a unique maximum point $x_m$ satisfying $f'(x_m)=0$, such that $f(x)$ is monotonically increasing on $(0,x_m)$ and monotonically decreasing on $(x_m,+\infty)$. Conclusion: For any $0<\beta<1$ and any $\alpha>0$, under the premise of a monotonic concave mobility, the system admits a unique positive steady-state solution, and no bifurcation or instability occurs.
\subsubsection{\texorpdfstring{Boundary Case $\beta=1$}{Boundary Case β=1}}
For $\beta=1$, $f(x)$ reduces to a linear function:
\[
f(x) = (\alpha - 1)x + 1.
\]
\begin{itemize}
  \item For $\alpha < 1$, the slope is negative; a unique positive solution $x = 1/(1-\alpha)$ exists and grows monotonically with $\alpha$;
  \item As $\alpha \to 1^-$, the solution diverges asymptotically (pole-type divergence, not a finite bifurcation);
\end{itemize}
The corresponding dimensional speed follows from $x=v/v_0$:
\begin{equation}\label{eq:v_beta1_exact}
	v = \frac{v_0}{1-\alpha}.
\end{equation}
The long-time limit of the mean-square displacement yields the exact expression for the effective diffusion coefficient (see SM Sec.~S3.3 for the Green--Kubo derivation):
\begin{equation}\label{eq:Deff_beta1_exact}
	\Deff = D_t + \frac{v^2}{2D_r} = D_t + \frac{v_0^2}{2D_r(1-\alpha)^2}.
\end{equation}
Linearizing around the steady state gives a recovery rate $\lambda \propto |f'(x_s)| = 1-\alpha$. With the deviation parameter $\varepsilon = 1-\alpha$ defined, the relaxation time satisfies
\begin{equation}
	\tau_{\text{rel}} = \frac{\tau_\text{rh}}{\varepsilon} \sim \varepsilon^{-1}.
\end{equation}
This $\varepsilon^{-1}$ slowing is the characteristic scaling of the pole-type divergence (unsaturated runaway of linear feedback), and belongs to a dynamical universality class distinct from the $\varepsilon^{-1/2}$ slowing of the saddle-node bifurcation (steady-state annihilation) discussed in Section~\ref{sec:beta2_scaling}.
\subsubsection{Monotonicity and Effective Diffusion Behavior}
Since $v = x\,v_0$ and $v_0$ is constant, it follows that $dv/d\alpha = v_0\,(dx/d\alpha) > 0$, meaning the steady-state speed increases strictly with nonlinearity strength.
Correspondingly, the effective diffusion coefficient $D_\text{eff} = D_t + v^2/(2D_r)$ also increases monotonically with $\alpha$: for $0<\beta<1$, it grows algebraically without bound as $\alpha\to\infty$ following the power law $\alpha^{2/(1-\beta)}$; for $\beta=1$, pole-type divergence occurs at the finite critical value $\alpha=1$. In neither case does a finite maximum exist.
\subsection{\texorpdfstring{Strong-Feedback Regime ($\beta>1$): Universality of Saddle-Node Bifurcation}{Strong-Feedback Regime (β>1): Universality of Saddle-Node Bifurcation}}
\subsubsection{Evolution of the Number of Solutions}
There exists a unique minimum point $x_m$ satisfying $f'(x_m)=0$, such that $f(x)$ is monotonically decreasing on $(0,x_m)$ and monotonically increasing on $(x_m,+\infty)$, with global minimum $f_\text{min}=f(x_m)$.
Three-stage evolution of the number of zeros:
\begin{enumerate}
	\item Subcritical regime ($\alpha<\alpha_c$): $f_\text{min}<0$. The function decreases from $f(0^+)=1>0$ to negative values and then increases to $+\infty$, yielding two intersections with the positive half-axis, corresponding to two steady-state solutions;
	\item Critical point ($\alpha=\alpha_c$): $f_\text{min}=0$. The function is exactly tangent to the horizontal axis, and the two solutions merge into a double root, corresponding to the saddle-node bifurcation point;
	\item Supercritical regime ($\alpha>\alpha_c$): $f_\text{min}>0$. The function lies entirely above the horizontal axis, no positive steady-state solution exists, and positive feedback runs away and the speed grows without bound. This runaway is a consequence of the ideal unbounded power-law model; high-shear rheological saturation in real fluids regularizes it to a finite high-speed behavior (see Section~\ref{sec:regularization}).
\end{enumerate}

\subsubsection{Exact Critical-Point Formula}
Solving the extremum condition $f'(x_c)=0$ and the tangency condition $f(x_c)=0$ simultaneously yields the general analytical expression for the critical point (see SM Sec.~S2.1 for a step-by-step derivation).
Rearranging gives the critical speed:
\begin{equation}\label{eq:xc_universal}
	x_c = \frac{\beta}{\beta-1}, \quad v_c = x_c v_0 = \frac{\beta}{\beta-1} v_0.
\end{equation}
Back-substitution yields the general closed-form expression for the critical nonlinearity strength:
\begin{equation}\label{eq:alphac_universal}
	\alpha_c = \frac{(\beta-1)^{\beta-1}}{\beta^\beta}
\end{equation}
Verification: Substituting $\beta=2$ gives $\alpha_c = 1^1/2^2 = 1/4$, which is fully consistent with the exact result in Section~\ref{sec:beta2}, confirming the correctness of the formula.
Furthermore, $\alpha_c(\beta)$ decreases monotonically with $\beta$: $\alpha_c\to1$ as $\beta\to1^+$, and $\alpha_c\sim 1/(e\beta)\to0$ as $\beta\to\infty$.

\subsubsection{Identification of Bifurcation Type}
This bifurcation satisfies all mathematical conditions for a saddle-node bifurcation:
\begin{enumerate}
	\item Non-degeneracy condition: At the critical point, the second derivative $f''(x_c) = \alpha_c \beta (\beta-1) x_c^{\beta-2} > 0 \neq 0$, so the fixed point is simply degenerate rather than higher-order degenerate;
	\item Transversality condition: The rate of change of the minimum with $\alpha$ satisfies $df_\text{min}/d\alpha |_{\alpha_c} = x_c^\beta > 0$.
\end{enumerate}

\subsection{Stability Correspondence and Universality Class}

\subsubsection{Stability Criterion for Steady States}
The linear stability of a steady-state solution is determined by the speed recovery dynamics: a steady state is stable if the speed spontaneously returns after a deviation, and unstable if the deviation grows indefinitely.
Based on the dimensionless deviation function $f(x)$, the criterion reads:
\[
\text{stable} \iff f'(x_s) < 0.
\]
This criterion is also equivalent to the mapping criterion $|g'(v_s)|<1$ of the quasi-steady map $g(v)=\mu(v)F_0$ (SM Secs.~S2.1 and S4.4).
\begin{itemize}
	\item Weak-feedback regime (any $\alpha>0$ for $\beta<1$; restricted to $\alpha<1$ for $\beta=1$): At the unique steady state, $f'(x_s)<0$, so it is always stable;
	\item Strong-feedback regime ($\beta>1$, subcritical): The low-speed root lies to the left of the minimum point (decreasing branch), with $f'(x_s)<0$, and is a stable fixed point; it connects continuously to the standard ABP result $v_0$ as $\alpha\to0$ and is the experimentally observable physical steady state. The high-speed root lies to the right of the minimum point (increasing branch), with $f'(x_s)>0$, and is an unstable fixed point, physically unobservable.
\end{itemize}

\subsubsection{Universality of Critical Scaling}
All systems with $\beta>1$ belong to the saddle-node bifurcation universality class, with identical critical scaling exponents; only the amplitudes depend on $\beta$:
\begin{itemize}
  \item Steady-state speed: $v_c - v_s \sim (\alpha_c - \alpha)^{1/2}$;
  \item Relaxation time: $\tau_\text{rel} \sim (\alpha_c - \alpha)^{-1/2}$;
  \item Derivative of effective diffusion: $dD_\text{eff}/d\alpha \sim (\alpha_c - \alpha)^{-1/2}$.
\end{itemize}

The above scaling relations are obtained from standard saddle-node bifurcation analysis (see SM Sec.~S2.2 for an explicit derivation in the $\beta=2$ case).

Phenomena such as critical slowing down and derivative divergence are common features of all strong-feedback systems, independent of the specific exponent.

We emphasize that numerical scaling verification has so far been performed only for $\beta=2$ (see SM Sec.~S4.4); the classification for general $\beta>1$ is based on the above analytical argument. Numerical verification for non-integer $\beta>1$ is left for future work.

\subsection{Continuous Transition and Physical Mechanism Interpretation}

\subsubsection{Smooth Matching of the Two Regimes}
As $\beta\to1^+$, the critical point of the strong-feedback regime continuously approaches the pole-type critical value of the weak-feedback regime.
This is in exact agreement with the critical value $\alpha=1$ at $\beta=1$ (see SM Sec.~S2.1 for a step-by-step expansion of the limit).
At the same time, the critical speed $x_c=\beta/(\beta-1)\to+\infty$, meaning the saddle-node bifurcation point recedes to infinity along the speed axis, which explains why no finite critical point exists on the $\beta\leq1$ side.

\subsubsection{Physical Picture Interpretation}
The physical essence of the classification lies in the growth pattern of positive feedback:
\begin{itemize}
	\item Weak feedback ($\beta\leq1$): Mobility grows sublinearly. The higher the speed, the weaker the marginal gain from positive feedback, so feedback never runs away. The system therefore remains monostable, and the speed grows gradually with nonlinearity strength;
	\item Strong feedback ($\beta>1$): Mobility grows superlinearly. The higher the speed, the stronger the positive feedback, forming a runaway loop of faster motion and lower effective drag. Beyond the critical threshold, steady states annihilate and dynamical instability sets in.
\end{itemize}

Supplementary results for the negative-nonlinearity control case are given in SM Sec.~S2.3.
Although no single-particle rheological realization of $\beta>1$ has been established, the mechanism is generic: any feedback map that develops a fold exhibits the same normal form and the same $\varepsilon^{-1/2}$ slowing, independent of microscopic detail (Section~\ref{sec:predictions} gives the corresponding test protocol).

\section{\texorpdfstring{Two Solvable Limits: $\beta=1/2$ and $\beta=2$}{Two Solvable Limits: β=1/2 and β=2}}
Section~\ref{sec:universal_classification} treated the boundary case $\beta=1$. Here we solve the two limits flanking it with the same four-step template (closed-form steady state, stability check, asymptotics, effective diffusion): the weak-feedback case $\beta=1/2$, realized by common shear-thinning fluids, and the strong-feedback case $\beta=2$, the minimal representative of the saddle-node class.
$\beta=1/2$ corresponds to a flow behavior index $n=1/2$, which falls within the typical rheological range of conventional power-law shear-thinning fluids: measured power-law indices of dilute xanthan gum aqueous solutions (0.1 wt\%, 25--75 °C) are $n\approx0.52$--$0.63$~\cite{sotocaballero2016rheological}, and those of dilute polyacrylamide solutions (0.2 wt\%, 25 °C) are $n\approx0.36$--$0.38$~\cite{ansari2020measurement}.
Both ranges bracket the value $n=1/2$ adopted in this work.

\subsection{Exact Steady-State Speed Solution and Uniqueness Verification}
The exact closed-form solution for the steady-state speed reads:
\begin{equation}\label{eq:v_beta05_exact}
	v = \frac{v_0}{4}\left(\alpha + \sqrt{\alpha^2 + 4}\right)^{\!2}.
\end{equation}
This solution exists and is unique for any real $\alpha$. The steady state is always stable. Physically, self-consistent feedback dynamics drives the speed back to steady state after a deviation (the recovery rate satisfies $\lambda \propto |f'(x_s)|>0$ with $f'(x_s)<0$, consistent with the sign convention noted in Section~\ref{sec:universal_classification}).

\subsection{Asymptotic Behavior}\label{sec:beta05}
For $\alpha\to\infty$, Eq.~\eqref{eq:v_beta05_exact} gives
\begin{equation}\label{eq:v_beta05_asymp}
	v \sim \alpha^2 v_0, \qquad \Deff \sim \frac{v_0^2}{2D_r}\,\alpha^4.
\end{equation}
The conclusion of existence and uniqueness of solutions still holds in the saturated model (a proof is given by the completeness theorem in Section~\ref{sec:reg_completeness}), because the feedback is naturally bounded.

\subsection{Effective Diffusion Coefficient}
Substituting Eq.~\eqref{eq:v_beta05_exact} into $\Deff = D_t + v^2/(2D_r)$ yields the exact closed-form expression for the effective diffusion coefficient:
\begin{equation}\label{eq:Deff_beta05_exact}
	\Deff = D_t + \frac{v_0^2}{32D_r}\left(\alpha + \sqrt{\alpha^2 + 4}\right)^{\!4}.
\end{equation}

\subsection{Experimental Significance}
For $n=1/2$, the conversion relation~\eqref{eq:alpha_explicit} specializes to
\[ \alpha = \frac{\eta_0\sqrt{C_\gamma}}{K}\sqrt{\frac{v_0}{a}} - 1. \]
The quantities $\eta_0$, $K$, $v_0$, and $a$ can be measured independently, and $C_\gamma$ is a prefactor of order unity.
Of the three exactly solvable examples, this case has the lowest experimental barrier: $\beta=1$ requires approaching the pole $\alpha=1$ and $\beta=2$ requires a superlinear feedback system, whereas $\beta=1/2$ is accessible with conventional shear-thinning fluids and standard rheological measurements.

\subsection{Numerical Verification}\label{sec:main_negctrl}
For $\beta=1/2$, the relative deviation of the extracted $\Deff$ from the closed-form solution \eqref{eq:Deff_beta05_exact} is less than $1.0\%$ over the entire range.
Even at the strongly nonlinear endpoint $\alpha=50$, the simulated steady-state speed $v\simeq2502\,v_0$ agrees with the exact solution \eqref{eq:v_beta05_exact}, with a deviation of only $0.08\%$ from the asymptotic law $\alpha^2 v_0$. This confirms the algebraic, always-stable behavior predicted for the weak-feedback regime.

\subsection{Self-Consistent Solution and Stability of the Steady-State Speed}\label{sec:beta2}
$\beta>1$ lies beyond the rheological index range of conventional single-component power-law fluids ($0<n<1$ corresponds to $0<\beta<1$). Its potential physical counterparts are generalized active systems with superlinear mobility feedback. A possible mechanistic analogy is a swimming sheet in a yield-stress fluid, where locomotion relies on swimming-induced local yielding~\cite{hewitt2017taylors}.
In the zero-thermal-noise limit, the speed self-consistency equation reads
\begin{equation}\label{eq:v_beta2_implicit}
	v = \mu(v)\,F_0 = v_0 + \alpha\frac{v^2}{v_0}.
\end{equation}
Rearranging into standard quadratic form and applying the quadratic formula yields two roots:
\begin{equation}\label{eq:v_beta2_exact}
	v_\pm = \frac{v_0\left(1\pm\sqrt{1-4\alpha}\right)}{2\alpha}.
\end{equation}
For $0<\alpha<\alpha_c=1/4$, the two positive roots are $v_\pm$. Rationalization gives $v_-=2v_0/(1+\sqrt{1-4\alpha})$, from which it follows that as $\alpha\to0^+$, $v_-=v_0(1+\alpha+2\alpha^2+O(\alpha^3))\to v_0$ (see SM Sec.~S3.4 for the term-by-term coefficient matching), while $v_+\sim v_0/\alpha\to\infty$.
At $\alpha=1/4$, the two roots merge into $v_c=2v_0$; for $\alpha>1/4$, no real steady-state solution exists.
Linear stability analysis confirms this classification. Using the dimensionless deviation function $f(x)=\alpha x^2+1-x$ ($x=v/v_0$) from Section~\ref{sec:universal_classification}, with $x_\pm=v_\pm/v_0$ denoting the dimensionless speeds of the two roots:
\begin{itemize}
  \item At the stable root $v_-$, substituting $x_\pm=(1\pm\sqrt{1-4\alpha})/(2\alpha)$ into $f'(x)=2\alpha x-1$ gives $f'(x_-) = -\sqrt{1-4\alpha} < 0$, corresponding to a stable fixed point;
  \item At the unstable root $v_+$, the same substitution into $f'(x)=2\alpha x-1$ gives $f'(x_+) = +\sqrt{1-4\alpha} > 0$, corresponding to an unstable fixed point.
\end{itemize}

\subsection{Crossover in Diffusion Dynamics and Saddle-Node Bifurcation}\label{sec:beta2_scaling}
When the discriminant $1-4\alpha=0$, the stable and unstable fixed points merge and a saddle-node bifurcation occurs, with the corresponding critical point given by
\begin{equation}\label{eq:critical_alpha}
	\alpha_c = \frac{1}{4}.
\end{equation}
Non-degeneracy condition: $f''(x_c)=2\alpha_c=1/2\neq0$, so the fixed point is simply degenerate. Transversality condition: $\partial f/\partial\alpha=x^2$ takes the value $x_c^2=4\neq0$ at the critical point $(x_c,\alpha_c)=(2,1/4)$.

\begin{figure}[!htb]
	\centering
	\includegraphics[width=0.65\columnwidth]{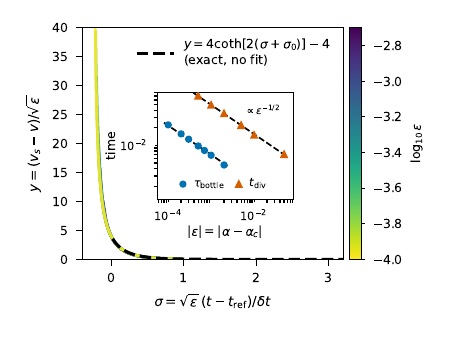}
	\caption{Critical slowing down of the $\beta=2$ saddle-node bifurcation (quasi-steady protocol). Main panel: stable-side relaxation curves ($\alpha\in[0.248,\,0.2499]$) collapse onto a single master curve after the universal rescaling $y=(v_s-v)/\sqrt{\varepsilon}$ and $\sigma=\sqrt{\varepsilon}\,(t-t_{\mathrm{ref}})/\delta t$. The black dashed line is the analytical solution of the saddle-node normal form, $y=4\coth[2(\sigma+\sigma_0)]-4$ with $\sigma_0=\tfrac12\,\mathrm{arctanh}\,\tfrac12$; the collapse uses zero free parameters and the rescaling exponent is fixed at its theoretical value $1/2$. Inset: two-sided log-log scaling test---the bottleneck traversal time $\tau_{\mathrm{bottle}}$ (stable side) and the runaway precursor time $t_{\mathrm{div}}$ (unstable side) versus $|\varepsilon|=|\alpha-\alpha_c|$, with measured slopes $-0.526$ and $-0.502$, consistent with $\varepsilon^{-1/2}$. Quantitative details are given in SM Sec.~S4.4.}
	\label{fig:scaling_collapse}
\end{figure}

Thermal noise does not enter the feedback loop, so the saddle node at the steady-state level is sharp; at the observable level its features are broadened, appearing as a dynamical crossover---the noise rounding familiar from pinning--depinning transitions~\cite{straube2024depinning}. To quantify this effect, define the deviation parameter $\varepsilon = \alpha_c - \alpha$ (consistent with SM Sec.~S2.2). The bifurcation features persist when $\text{Pe}^{-2} \ll \varepsilon$, and are broadened by noise when $\varepsilon \sim \text{Pe}^{-2}$. For $\text{Pe}>10$, this crossover width is much smaller than the parameter tuning range and the features remain observable.
The quantitative validity boundary of the adiabatic closure near a saddle-node fold is derived in SM Sec.~S1.2.
The first-order perturbative result for the effective diffusion coefficient reads
\begin{equation}\label{eq:Deff_beta2_final}
	\Deff=D_t+\frac{v_0^2}{2D_r}+\frac{\alpha v_0^2}{D_r}+O(\alpha^2).
\end{equation}
The full $O(\alpha^2)$ derivation is presented in SM Sec.~S3.2.
Near the critical point, the effective diffusion coefficient approaches a finite maximum value:
\[
\Deff^{(\max)} = D_t + \frac{2 v_0^2}{D_r}.
\]
The first derivative diverges at the critical point, with a vertical tangent, consistent with the universal scaling behavior of saddle-node bifurcations.
A detailed analysis of critical scaling laws and critical slowing down is given in SM Sec.~S2.2. Its core results, as the critical point is approached from below, are: 
(i) The steady-state speed satisfies $v_-=2v_0\left(1-2\sqrt{\varepsilon}+4\varepsilon+O(\varepsilon^{3/2})\right)$, i.e., the stable branch approaches the critical speed $v_c=2v_0$ as $v_c-v_-\sim\varepsilon^{1/2}$;
(ii) The effective diffusion coefficient satisfies $\Deff=D_t+\dfrac{2v_0^2}{D_r}\left(1-4\sqrt{\varepsilon}+12\varepsilon+O(\varepsilon^{3/2})\right)$, whose first derivative $d\Deff/d\alpha\sim\varepsilon^{-1/2}$ diverges at the critical point;
(iii) The relaxation time near the steady state diverges as $\tau_{\text{rel}}\sim\varepsilon^{-1/2}$, i.e., critical slowing down.
All three scaling laws belong to the saddle-node class, with the exponent $1/2$ holding for all systems with $\beta>1$ (Section~\ref{sec:universal_classification}). Their dynamical numerical verification is presented in SM Sec.~S4.4 (Fig.~\ref{fig:scaling_collapse}).

\begin{figure}[!htb]
	\centering
	\includegraphics[width=0.6\columnwidth]{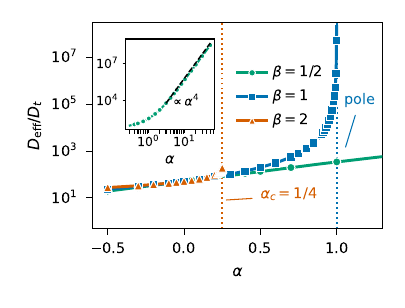}
	\caption{Effective diffusion coefficient $\Deff(\alpha)$ for the three feedback exemplars: analytical closed-form solutions (curves) versus frozen-mobility protocol simulations (symbols), with a global maximum relative deviation of $1.75\%$ across the 83 production simulations.
	$\beta=1/2$ (green): no instability over the full range (inset: log-log extension up to $\alpha=50$ with the pure $\alpha^4$ reference slope); $\beta=1$ (blue): pole-type divergence as $\alpha\to1^-$; $\beta=2$ (orange): stable-branch annihilation at the saddle node $\alpha_c=1/4$. Numerical protocols are given in SM Sec.~S3.1.}
	\label{fig:deff_three_cases}
\end{figure}

Taken together, the analytical closed-form solutions, asymptotic expansions, and critical scaling laws for the three exemplars are summarized in Fig.~\ref{fig:deff_three_cases}.

The three solved cases span the classification: $\beta=1/2$ grows algebraically and never destabilizes; $\beta=1$ diverges in a pole, with $(1-\alpha)^{-1}$ slowing characteristic of unsaturated linear runaway; $\beta=2$ annihilates its steady state at a finite $\alpha_c$, with $\varepsilon^{-1/2}$ slowing of the saddle-node class. The frozen-mobility protocol (SM Sec.~S3.1) reproduces every closed form to a maximum relative deviation of $1.75\%$; the quasi-steady protocol (SM Sec.~S4.4) confirms dynamical accessibility and branch selection.

\section{Rheological Saturation Regularization}\label{sec:regularization}
The ideal power-law model assumes that mobility increases indefinitely with speed, which is inconsistent with the physical properties of real fluids.

\subsection{Rheological Saturation Regularization Model}\label{sec:reg_model}
We construct a regularized mobility that satisfies power-law behavior at low speeds and saturation at high speeds:
\begin{equation}\label{eq:mu_reg}
	\mu_{\text{reg}}(v) = \mu_0\left[1 + \alpha\frac{(v/v_0)^\beta}{1 + (v/v_{\text{sat}})^\beta}\right]
\end{equation}
where $v_{\text{sat}}$ is the rheological saturation characteristic speed, i.e., the speed at which the viscosity transitions from the power-law regime to the high-shear plateau.
The model has the following properties:
\begin{itemize}
\item Low-speed limit ($v \ll v_{\text{sat}}$): the term $(v/v_{\text{sat}})^\beta$ in the denominator is negligible, and the mobility reduces to the original power-law mobility, corresponding to the intermediate shear regime;
\item High-speed limit ($v \gg v_{\text{sat}}$): the fraction approaches $(v_{\text{sat}}/v_0)^\beta$, and the mobility saturates at the asymptotic value $\mu_0\left[1+\alpha\left(v_{\text{sat}}/v_0\right)^\beta\right]$, corresponding to the high-shear viscosity plateau;
\item Positivity constraint: for $\alpha<0$ (negative-feedback control, included only as a phenomenological analogy for shear-thickening trends; see SM Sec.~S2.3), we require $|\alpha| < (v_0/v_{\text{sat}})^{\beta}$; otherwise, $\mu_{\text{reg}}<0$ in the high-speed limit, violating dissipative consistency.
\end{itemize}
The regularized mobility is the simplest choice in the class of smooth, single-scale saturation functions; the robustness of the results against this choice is confirmed in SM Sec.~S4.2.
\subsection{Steady-State Speed Equation and Nondimensionalization}\label{sec:reg_nondim}
We introduce the dimensionless speed $s\equiv v/v_{\text{sat}}$, the saturation strength $h\equiv v_0/v_{\text{sat}}$, and the dimensionless nonlinearity strength $\alpha^*\equiv\alpha h^{1-\beta}$.

\begin{equation}\label{eq:steady_x}
s = h + \alpha^*\,\frac{s^\beta}{1+s^\beta}.
\end{equation}

Rearranging Eq.~\eqref{eq:steady_x} gives the cubic polynomial in $s$:

\begin{equation}\label{eq:cubic_f}
R(s) = s^3 - (h+\alpha^*)\,s^2 + s - h = 0.
\end{equation}
With the residual $R(s)\equiv s^3-(h+\alpha^*)\,s^2+s-h$, the steady states are the positive real roots of $R(s)=0$; a straightforward reduction is given in SM Sec.~S4.1.

\subsection{Self-Consistency Equation, Critical Condition, and Exact Parametrization}\label{sec:reg_critical}
Eliminating the combined parameter $h+\alpha^*$ by solving $R(s)=0$ and $R'(s)=0$ simultaneously yields the exact closed-form parametrization of the critical point:
\begin{equation}\label{eq:vsat_criterion}
\text{the bifurcation survives if and only if }\; v_{\text{sat}}\geq3\sqrt{3}\,v_0
\end{equation}

\begin{equation}\label{eq:alphac_regime_c}
\alpha_c(v_{\text{sat}}) = \frac{(1+s^2)^2(1-s^2)}{4}, \qquad v_{\text{sat}} = \frac{2 v_0}{s-s^3}, \quad s\in\left(0,\tfrac{1}{\sqrt{3}}\right].
\end{equation}

Equation~\eqref{eq:alphac_regime_c} parametrizes the $s_1$ branch, which evolves continuously from the physical low-speed steady state at $\alpha=0$; the other positive root $s_2\in(1/\sqrt3,1)$ of the saddle-node condition $s^3-s+2h=0$ corresponds to the saddle-node point of the high-saturation-speed branch, which does not affect the low-speed physical branch (SM Sec.~S4.2).

\subsection{Three-Regime Classification of Rheological Saturation}\label{sec:reg_three_regime}
The three regimes are named by their physical behavior: Regime A (strong saturation, $v_{\text{sat}}<3\sqrt{3}\,v_0$)---no bifurcation, speed increases monotonically; Regime B (critical saturation, $v_{\text{sat}}=3\sqrt{3}\,v_0$)---cusp catastrophe where the bifurcation emerges; Regime C (weak saturation, $v_{\text{sat}}>3\sqrt{3}\,v_0$)---saddle-node bifurcation preserved with a varying critical point.

\begin{figure}[!htb]
  \centering
  \includegraphics[width=0.6\columnwidth]{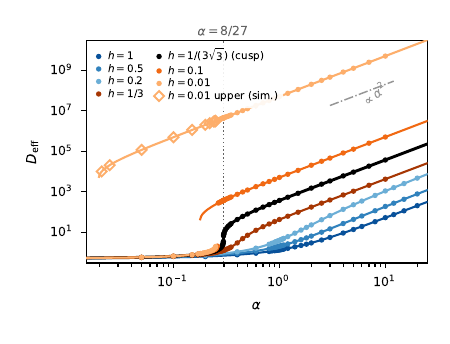}
  \caption{Family of $\Deff(\alpha)$ curves for the regularized model (log--log). Blue: $\beta=1$, $h=1,0.5,0.2$---pole rounded to smooth crossover. Orange: $\beta=2$, $h=1/3,0.1,0.01$. Black: critical $\beta=2$, $h=1/(3\sqrt3)\approx0.192$ (cusp). Regime~A: monotonic; B: cusp; C: saddle-node gap. Symbols: frozen-mobility protocol (SM Sec.~S3.1); open diamonds: upper-branch states reached from a high-speed initial condition ($h=0.01$). Dash-dotted: $\alpha^2$ reference slope.}
  \label{fig:deff_regularized}
\end{figure}

The resulting family of $\Deff(\alpha)$ curves across the three regimes is shown in Fig.~\ref{fig:deff_regularized}.

The maximum critical strength is attained at the Regime~B endpoint ($s=1/\sqrt{3}$, $v_{\text{sat}}=3\sqrt{3}\,v_0$):
\begin{equation}\label{eq:alphac_regime_b}
\alpha_c^{\max} = \frac{8}{27} \approx 0.296,\qquad \frac{\alpha_c^{\max}}{1/4} = \frac{32}{27},\quad \text{relative increase }\frac{5}{27}\approx18.5\%.
\end{equation}

As $v_{\text{sat}}\to\infty$, $\alpha_c$ approaches the unsaturated value $1/4$ from above according to $\alpha_c\simeq\tfrac{1}{4}\left(1+4 v_0^2/v_{\text{sat}}^2\right)$ (SM Sec.~S4.2); spot checks at $v_{\text{sat}}=6,\,10,\,100\,v_0$ against Eq.~\eqref{eq:alphac_regime_c} give $\alpha_c=0.282,\,0.260,\,0.2501$, respectively, with the asymptotic formula giving $0.2778,\,0.2600,\,0.2501$ (error $O(v_0^4/v_{\text{sat}}^4)$, below the per mille level for $v_{\text{sat}}\geq15\,v_0$).

\subsection{\texorpdfstring{Regularization for the $\beta=1$ Case: Rounding of Pole Divergence}{Regularization for the β=1 Case: Rounding of Pole Divergence}}\label{sec:reg_beta1}
As noted in Section~\ref{sec:universal_classification}, the unregularized model shows pole-type divergence at $\beta=1$ ($v\to\infty$ as $\alpha\to1^-$). After introducing the regularized mobility, the steady-state equation for $\beta=1$ reduces to a quadratic (here $\alpha^*=\alpha$ since $h^{\beta-1}=1$):
\begin{equation}\label{eq:beta1_reg_quad}
s^2 + (1 - h - \alpha^*)\,s - h = 0.
\end{equation}

By Vieta's formulas, the product of the two roots is $-h<0$ and the discriminant $(1-h-\alpha^*)^2+4h>0$ always holds, so there is exactly one positive root for any real $\alpha^*$:
\begin{equation}\label{eq:beta1_reg_root}
s = \frac{\sqrt{(1-h-\alpha^*)^2 + 4h}\; - (1-h-\alpha^*)}{2}.
\end{equation}

As $v_{\text{sat}}\to\infty$ ($h\to0$), Eq.~\eqref{eq:beta1_reg_quad} reduces to $(1-\alpha^*)s - h = 0$ in the bounded region, exactly recovering the linear equation and the pole $\alpha=1$ of the original model; the regularized results connect continuously with the original model.
The pole divergence is eliminated, and the speed remains finite and unique for all nonlinearity strengths. We examine its physical behavior:
\begin{itemize}
\item Finite speed at the original pole position: At $\alpha^*=1$ ($h\ll1$), $s \simeq \sqrt{h}+h/2$, i.e., $v\big|_{\alpha=1} \simeq \sqrt{v_0 v_{\text{sat}}}+\tfrac12 v_0$. The divergence is thus rounded into a finite value on the order of the geometric mean.
\item Strongly nonlinear limit ($\alpha^*\gg1$): $s \simeq \alpha^*$, i.e., $v \simeq \alpha v_{\text{sat}}$, with effective diffusion $\Deff \sim (\alpha v_{\text{sat}})^2/(2D_r)$; neither speed nor diffusion has a finite upper bound as functions of $\alpha$.
\item Uniqueness and stability: With phenomenological relaxation dynamics $\tau_\text{rh}\,\dot{v} = \mu_{\text{reg}}(v)F_0 - v$, the relaxation rate at the positive root always satisfies $\lambda = (h+s^2)/[s(1+s)] > 0$, so the unique steady state is always stable; the peak relaxation time occurs near $\alpha^*\simeq1$, with $\tau_{\max} \sim \tau_\text{rh}/(2\sqrt{h})$, diverging as $h^{-1/2}$ when saturation weakens, smoothly recovering the critical slowing down of the unregularized model.

\item Saturation onset marker: The nonlinearity strength required for the steady-state speed to reach the rheological saturation speed ($s=1$) is $\alpha_s = 2(1-v_0/v_{\text{sat}}) \xrightarrow{v_{\text{sat}}\to\infty} 2$, i.e., entering the saturation regime requires a strength about twice the original pole strength.
\end{itemize}

\subsection{Completeness Theorem for Regularization in the Weak-Feedback Regime}\label{sec:reg_completeness}
The proof of unique stability covering the entire $0<\beta<1$ interval is given in SM Sec.~S4.3 (no new regularization physics arises in this interval).

For general $0<\beta<1$ in the regularized model, the large-$\alpha$ asymptotics changes from power-law growth $v\sim\alpha^{1/(1-\beta)}v_0$ in the ideal model to saturation-controlled linear growth
\[
v \simeq \alpha\, v_{\text{sat}}^\beta v_0^{\,1-\beta}, \qquad \Deff \sim \frac{\left(\alpha\, v_{\text{sat}}^\beta v_0^{\,1-\beta}\right)^2}{2D_r} \qquad (\alpha^*\gg1).
\]

\subsection{Summary of Dynamical Verification}\label{sec:dynamics_summary}
\begin{figure}[!tp]
	\centering
	\includegraphics[width=0.8\columnwidth]{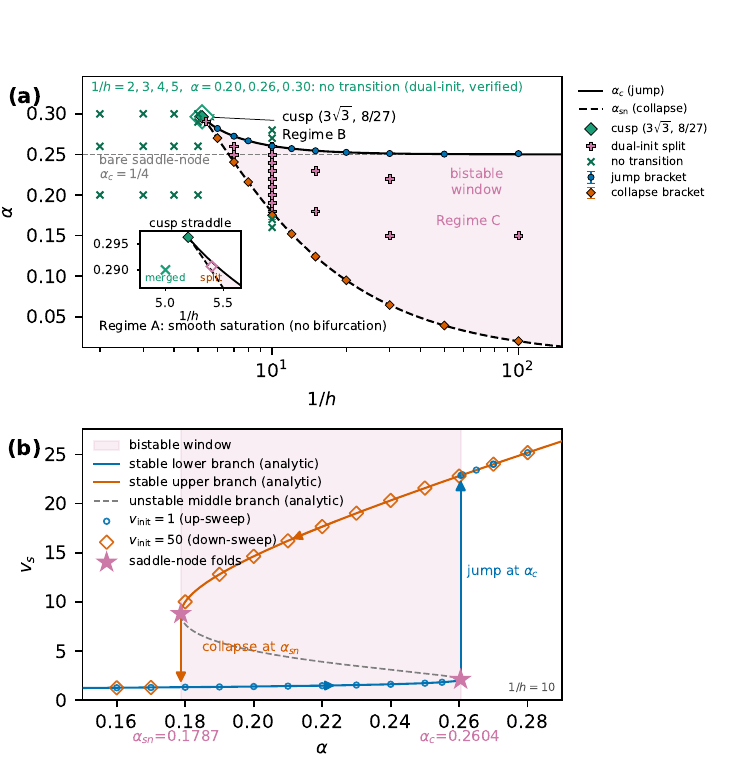}
	\caption{(a)~Bifurcation phase diagram of the regularized $\beta=2$ model in the $(1/h,\alpha)$ plane. The solid curves are analytic folds $\alpha_c(1/h)$ (jump) and $\alpha_{\mathrm{sn}}(1/h)$ (collapse), joining at the cusp $(3\sqrt{3},\,8/27)$; the shaded bistable window (Regime~C) widens with increasing $1/h$. Symbols show quasi-steady simulation results: blue open circles, jump brackets; orange open diamonds, collapse brackets; pink plus signs, dual-init splits (bistability); green crosses, no transition. The inset zooms in on the cusp ($3\sqrt{3}\approx5.196$), where the transition brackets are merged at $1/h=5.0$ and split at $1/h=5.4$. (b)~Hysteresis loop at $1/h=10$ ($v_{\text{sat}}=10v_0$). The blue and orange solid curves are the analytic stable lower and upper branches, and the gray dashed curve is the unstable middle branch. The up-sweep ($v_{\mathrm{init}}=1$; blue open circles) jumps at $\alpha_c=0.2604$, and the down-sweep ($v_{\mathrm{init}}=50$; orange open diamonds) collapses at $\alpha_{\mathrm{sn}}=0.1787$; pink stars mark the saddle-node fold points. The shaded band marks the bistable window between the two thresholds. Quantitative details are given in SM Sec.~S4.4.}
	\label{fig:phase_diagram_hysteresis}
\end{figure}

Quasi-steady simulations close the loop between algebraic fixed points and relaxation dynamics: the hysteresis loop at $v_{\text{sat}}=10v_0$ brackets $\alpha_c$ within $5\times10^{-4}$ of the theoretical value $0.2604$ (Fig.~\ref{fig:phase_diagram_hysteresis}(b)); relaxation curves on both sides of the fold collapse onto the parameter-free master curve with two-sided $\varepsilon^{-1/2}$ scaling (measured exponents $0.526$ and $0.502$; Fig.~\ref{fig:scaling_collapse}); and in Regime A all 24 runs from two extreme initial conditions coalesce on the unique root to within $10^{-14}$, excluding hidden bistability (SM Sec.~S4.4).

\section{Testable Predictions}\label{sec:predictions}
Our theoretical framework yields the following testable predictions. Experimentally, $\alpha$ is calculated from independently measured fluid and particle parameters rather than fitted, and the predictions apply to externally driven or drag-dominated transport with a propulsion force decoupled from the rheological environment. The numerical checks of the closed forms and the dynamical tests underlying these predictions are collected in SM Secs.~S3.1 and S4.4.

\subsection*{Prediction 1: Diffusion-enhancement scaling law in the weak-feedback regime}
For a system with a given flow behavior index, in the weak-feedback power-law regime $0<\beta<1$ (i.e., $0<n<1$), when the steady-state speed lies in the intermediate power-law window $v_0\ll v\ll v_{\text{sat}}$ (this window exists provided that $v_{\text{sat}}\gg v_0$; for $\beta=1/2$ this window corresponds to $1\ll\alpha\ll\sqrt{v_{\text{sat}}/v_0}$), the effective diffusion coefficient follows universal scaling with the nonlinearity strength (scaling derivation in Section~\ref{sec:universal_classification}; exact-solution verification for $\beta=1/2$ is given in Section~\ref{sec:beta05}):

\begin{equation}\label{eq:prediction_scaling}
	\Deff - D_t \sim \alpha^{2/(1-\beta)} = \alpha^{2/n}.
\end{equation}

The scaling exponent is determined solely by the flow behavior index $n$ ($\beta=1-n$). For example, if independent rheometer measurements give $n=1/2$ for a shear-thinning fluid, the theoretical prediction reads $\Deff - D_t \sim \alpha^4$.

$\alpha$ follows from the measured ($\eta_0$, $K$, $n$) and ($a$, $v_0$) via the conversion relations of Section~\ref{sec:param_mapping}; the $\Deff$--$\alpha$ curve is then fitted, and the scaling exponent is extracted on logarithmic axes and compared with the theoretical prediction $2/n$. The experimental fitting protocol (amplitude, background subtraction, fitting window, and statistical-uncertainty reporting) is detailed in SM Sec.~S5.1.

The distinguishing feature of this scaling law is that the exponent is not treated as a free fitting parameter, but is locked to $2/n$ by the flow behavior index measured independently with a rheometer. 

This scaling law does not apply to the $\beta=1$ pole boundary or the $\beta>1$ strong-feedback regime. The quantitative comparison of this prediction is premised on the applicable range of the effective mobility approximation (SM Sec.~S1.2). For free-swimming microswimmers relying on specific propulsion gaits, shear-thinning can either enhance or suppress the swimming speed~\cite{datt2015squirming,datt2018dynamics}; in this case, the amplitude and even the sign of this scaling law may be modified by the gait, and its applicability must be evaluated on a case-by-case basis.

\subsection*{Prediction 2: Crossover of growth laws in the high-shear regime}
From the large-$\alpha$ asymptotic results of the saturation regularization model in Section~\ref{sec:regularization} (dynamical verification in SM Sec.~S4.4), in the weak-feedback regularized regime without saddle-node bifurcation ($0<\beta\leq1$), when the steady-state speed far exceeds the rheological saturation characteristic speed $v_{\text{sat}}$, the mobility enters the high-shear plateau, and the steady-state speed transitions from power-law growth to linear growth with $\alpha$. Correspondingly, the growth law of the diffusion coefficient crosses over from ideal power-law scaling to saturation-controlled quadratic growth (the high-shear asymptotics of strong-feedback systems with $\beta>1$ are discussed only on the stable branch of the regularization framework):
\begin{equation}\label{eq:prediction_linear}
	\Deff - D_t \propto \alpha^2 v_{\text{sat}}^{2\beta} v_0^{2(1-\beta)}, \qquad v \gg v_{\text{sat}}.
\end{equation}

Experimentally, this crossover behavior can be observed via diffusion measurements in the high-speed regime. The rheological saturation characteristic speed
$v_{\text{sat}}$ can be estimated at leading order from the intersection position of the two asymptotes of power-law scaling and quadratic growth (theoretically the intersection corresponds to $v=v_{\text{sat}}$, but experimentally the intersection position depends on the fitting window of the asymptotes and the determination of the proportionality coefficient, yielding an approximate measurement of the effective characteristic speed). By combining this with the particle radius and working within the applicable range of the effective mobility approximation, one can obtain an equivalent estimate of the high-shear limiting viscosity plateau of the fluid, whose quantitative accuracy is constrained by the approximation boundary and the uncertainty in $C_\gamma$. The existence of rheological saturation provides quantitative guidance for the design of saturation crossover experiments: the high-shear plateau must be reached before the pole or bifurcation is encountered.

This prediction provides a model-dependent, indirect route for characterizing microscale local rheological parameters. The regularized model predicts that the growth-law crossover is rounded rather than sharp, with a rounding width controlled by $v_{\text{sat}}/v_0$. For the $\beta=1$ weak-feedback boundary case, the pole divergence is rounded by rheological saturation into a finite smooth crossover. Its dynamical fingerprint is a peak of the relaxation time near the original pole position (Section~\ref{sec:reg_beta1}), observable via perturbation-recovery experiments.

\subsection*{Prediction 3 (theoretical corollary): Instability threshold and critical behavior in the strong-feedback regime}
Mature single-particle realizations of the $\beta>1$ regime are, to our knowledge, lacking. If a future active system is found to display superlinear mobility feedback ($\beta>1$), the following scaling can be tested. If the system allows the definition of an effective single-particle mobility, one can attempt to calibrate the effective feedback exponent $\beta$ from the mobility--speed relation in the low-activity regime, whose validity must be verified by independent measurements of the specific system.

When the feedback strength exceeds the critical value $\alpha_c=(\beta-1)^{\beta-1}/\beta^\beta$ [Eq.~\eqref{eq:alphac_universal}], the steady-state diffusion solution annihilates: in the ideal model the particle speed grows continuously, while in real experiments the speed rises rapidly, until limited by higher-order effects not included in the ideal model, such as inertia, higher-order rheological saturation, or geometric confinement. When rheological saturation is present, the measurable instability or jump position follows the regularized threshold in Section~\ref{sec:regularization}; for example, the critical point in the $\beta=2$ weak-saturation regime (Regime C) is shifted upward relative to the bare value $\alpha_c=1/4$.

This phase diagram structure can also be verified: the existence of a saddle-node bifurcation requires $v_{\text{sat}}\geq3\sqrt{3}\,v_0$ (Eq.~\eqref{eq:vsat_criterion}), and $\alpha_c$ reaches its maximum value $8/27$ at the critical saturation endpoint (Eq.~\eqref{eq:alphac_regime_b}). This can be tested by scanning $v_{\text{sat}}$ and observing the appearance and disappearance of the bifurcation (the three-Regime structure has so far been established only for $\beta=2$).

Near the threshold, the derivative $d\Deff/d\alpha$ of the diffusion coefficient diverges as $(\alpha_c-\alpha)^{-1/2}$; in the near-critical region with $\varepsilon=\alpha_c-\alpha\gtrsim\text{Pe}^{-2}$ (the bifurcation is sharp at the $v_s$ level, while finite thermal noise broadens the divergent feature into a dynamical crossover at the observational level), one can apply a perturbation by instantaneously changing the external drive or equivalent propulsion strength and observe the speed recovery process. The recovery time shows critical slowing down (critical scaling derivation and numerical verification in SM Secs.~S2.2 and S4.4), a typical signature of saddle-node bifurcations. 

This instability belongs to the saddle-node class; if bifurcations in systems such as those driven by external potentials are also of saddle-node type, their critical scaling exponent ($1/2$) agrees with that of this work, but the physical origin is essentially different: the present instability arises from endogenous positive-feedback runaway in the self-feedback loop, rather than from competition between external factors (a comparison of steady-state behaviors between the exogenous friction-form model and the present mobility-form model is given in SM Sec.~S1.3). Detailed test protocols for the three predictions are given in SM Sec.~S5.1.

\subsection*{Comparison with existing constant-force transport experiments}

Existing sedimentation data already realize the $\beta<1$ regime of the
present model. In the xanthan-gum series of
Ref.~\cite{mrokowska2019viscoelastic}, the Cross rate constant $p$ of the
published rheometric fit ($n=1-p$ in the power-law window, hence $\beta=p$)
spans $0.45$--$0.70$ across six concentrations, realizing $\beta=1/2$ at
$C\approx0.5$~g/L; all values lie below unity, and accordingly no bistability
or velocity runaway is reported (the velocity fluctuations observed there are
attributed by the authors to viscoelastic wake dynamics, not to a mobility
instability). The measured settling velocities exceed the Stokes prediction at
the zero-shear viscosity by factors $3.4$--$10.3$
(Table~\ref{tab:mrokowska})---a direct signature of the mobility feedback.
The steady-state prediction of the present model, anchored to the published
rheometric fits with no adjustable parameter beyond the $O(1)$ prefactor
$C_\gamma$ of Eq.~\eqref{eq:shear_scaling}, brackets the measured velocities
within a factor of $2.2$ (predicted-to-measured ratios $0.65$--$2.17$ over the
full series); the residual deviation is consistent with the neglected
viscoelastic extensional drag (a negative wake is observed in the same
experiments) and with the amplification of rheometric uncertainty by the
feedback mechanism itself (SM Sec.~S6).

In a complementary driven geometry, micrometer-scale spheres pulled by
magnetic forces through $\lambda$-DNA solutions exhibit an apparent mobility
that grows with the driving force instead of remaining constant as in
Newtonian control fluids, and the particle-scale apparent viscosity collapses
onto the bulk flow curve measured by a conventional rheometer
\cite{cribb2010cylinders}. The rheometric characterization of these solutions
corresponds to $\beta\simeq0.85$ ($0.7$~mg/ml) and $\beta\simeq0.97$
($2.0$~mg/ml, extrapolated high-concentration fit); consistently with the
weak-feedback classification, no velocity instability or bistability was
reported in that driven transport either.

\begin{table}[!htb]
	\caption{Constant-force settling of a sphere (diameter $1.588$\,mm) in
		xanthan-gum solutions: data of Ref.~\cite{mrokowska2019viscoelastic} versus
		the steady-state prediction of the present model. $\beta=p$ is the Cross rate
		constant of the published rheometric fit (Table T1 in the Supplement of
		Ref.~\cite{mrokowska2019viscoelastic}), identified with the feedback exponent
		of the present model; $\beta=1/2$ is realized at $C\approx0.5$~g/L (bold).
		$U_{\mathrm{meas}}$ is from the published fit $U(C)=a\,e^{bC}$ (Table T2 in
		the same Supplement); $U/U_S(\eta_0)$ is the enhancement over the Stokes
		velocity at the zero-shear viscosity. $U_{\mathrm{pred}}/U_{\mathrm{meas}}$
		is the prediction with no adjustable parameter beyond the $O(1)$ prefactor
		$C_\gamma$ of Eq.~\eqref{eq:shear_scaling}, bracketed by $C_\gamma=1/2$ and
		$C_\gamma=1$; the latter corresponds to the convention $\dot\gamma=2U/d$
		adopted in Ref.~\cite{mrokowska2019viscoelastic}. $^\dagger$The modified
		Reynolds number exceeds unity at this concentration (cf.\ Fig.~S4 of the
		Supplement of Ref.~\cite{mrokowska2019viscoelastic}); the creeping-flow
		balance is approximate there.}
	\label{tab:mrokowska}
	\begin{ruledtabular}
		\begin{tabular}{ccccc}
			$C$ [g/L] & $\beta=p$ & $U_{\mathrm{meas}}$ [mm/s] & $U/U_S(\eta_0)$ &
			$U_{\mathrm{pred}}/U_{\mathrm{meas}}$ \\
			\colrule
			$0.25^\dagger$ & $0.449$ & $33.65$ & $10.3$ & $0.83$--$1.20$ \\
			$0.50$ & $\mathbf{0.529}$ & $12.63$ & $8.5$ & $0.76$--$1.28$ \\
			$0.75$ & $0.629$ & $4.74$ & $6.0$ & $0.84$--$1.77$ \\
			$1.00$ & $0.672$ & $1.78$ & $4.0$ & $0.96$--$2.17$ \\
			$1.25$ & $0.681$ & $0.67$ & $4.0$ & $0.68$--$1.33$ \\
			$1.40$ & $0.697$ & $0.37$ & $3.4$ & $0.65$--$1.15$ \\
		\end{tabular}
	\end{ruledtabular}
\end{table}

\section{Conclusions and Outlook}\label{sec:conclusion}

This work moves beyond the assumption of exogenously given fluid properties in
point-particle active transport and incorporates self-induced mobility feedback
into a unified description of the dynamics. The resulting classification is
controlled solely by the mobility-feedback exponent $\beta$: a unique stable
state for $\beta<1$ at any $\alpha$, a pole at $\beta=1$, and a saddle-node
bifurcation beyond $\alpha_c(\beta)=(\beta-1)^{\beta-1}/\beta^\beta$ for
$\beta>1$---two instability types in distinct dynamical universality classes,
with $(1-\alpha)^{-1}$ slowing at the pole and $\varepsilon^{-1/2}$ critical
slowing down at the saddle node. Closed-form solutions at $\beta=1/2$, $1$, and
$2$ span the classification. Rheological saturation regularizes the ideal
unbounded model and yields a phase diagram of three regimes: the $\beta=2$
bifurcation survives if and only if $v_{\text{sat}}\geq3\sqrt{3}\,v_0$, with the
critical strength peaking at $\alpha_c^{\max}=8/27$ at the cusp. The $\beta=1$
pole is replaced by a finite smooth crossover. Frozen-mobility simulations
reproduce the closed forms to within $1.75\%$, and quasi-steady simulations
confirm that the steady states are dynamically accessible and that branch
selection follows the predicted criterion, with hysteresis and the two-sided
$\varepsilon^{-1/2}$ scaling.

The framework differs from exogenous nonlinear-friction
models~\cite{lindner2007diffusion,lindner2008diffusion} in the origin of the
feedback, which is rheological self-consistency rather than prescribed
friction. It differs from power-law memory-kernel
models~\cite{quevedo2026active} in that the feedback is instantaneous and
Markovian, reducing the steady-state problem to an algebraic equation with
exact solutions and sharp thresholds. We propose three experimental tests, in
increasing order of experimental demand: the $\beta<1$ diffusivity scaling
$\Deff-D_t\sim\alpha^{2/n}$ in conventional shear-thinning
fluids~\cite{sotocaballero2016rheological,ansari2020measurement}, with the exponent locked to
$2/n$ by an independent rheometer measurement of $n$ rather than by fitting;
the high-shear crossover of growth laws controlled by $v_{\text{sat}}$; and
the $\beta>1$ saddle-node threshold and critical behavior.

Existing constant-force experiments already realize the weak-feedback side of
this classification: in the xanthan-gum sedimentation series of
Ref.~\cite{mrokowska2019viscoelastic} the published Cross rate constants
realize $\beta=0.45$--$0.70$, including $\beta=1/2$; the measured settling
velocities exceed the zero-shear Stokes prediction by factors $3.4$--$10.3$
and are bracketed by the zero-parameter prediction within a factor of $2.2$
(SM Sec.~S6); and in magnetophoretic transport through $\lambda$-DNA
solutions~\cite{cribb2010cylinders} the mobility grows with the driving force
with no reported instability, as the $\beta<1$ classification requires.

The quantitative reach of the framework is bounded by the effective scalar
mobility approximation and the constant-propulsion-force assumption: comparison
is limited to externally driven or drag-dominated transport, and for
free-swimming microswimmers gait-dependent corrections can alter the magnitude
and even the sign of the predicted
laws~\cite{datt2015squirming,datt2018dynamics}. Within the model, the critical
scaling has been verified numerically only for $\beta=2$, leaving non-integer
$\beta>1$ untested; single-particle realizations of the strong-feedback regime are, to our
knowledge, still lacking ($\beta>1$ corresponds to $n<0$, a negative-slope
branch of the flow curve that cannot be realized as the stable steady-shear
response of a simple fluid), with yield-stress fluids providing at present only a mechanistic analogy~\cite{hewitt2017taylors}. Beyond the model,
the feedback can be generalized to memory-kernel and viscoelastic forms, the
propulsion force can be allowed to depend on the rheological environment, and
multiparticle interactions, microchannel confinement, and wall-rheology
coupling are the natural route from this single-particle benchmark to
realistic settings.

\begin{acknowledgments}
	The AI tools DeepSeek-R1-0528 and GLM-5.3 were used under the author's
	direction for code development and language editing; all simulations were
	executed and all outputs verified locally by the author, who takes full
	responsibility for the work.
\end{acknowledgments}

\section*{Declarations}

\subsection*{Funding}
The author declares that no external funding was received for this research.

\subsection*{Availability of data and material}
The code, data, and verification scripts supporting the findings of
this article are openly available on Zenodo~\cite{he2026replication}
at \url{https://doi.org/10.5281/zenodo.24310222} (Version~1.3).
Raw simulation outputs beyond those in the archive are
available from the corresponding author upon reasonable request.

\subsection*{Competing interests}
The author declares no competing financial or non-financial interests.

\subsection*{Authors contributions}
Not applicable.

\setcounter{section}{0}
\setcounter{equation}{0}
\setcounter{figure}{0}
\setcounter{table}{0}

\renewcommand{\thesection}{S\arabic{section}}
\renewcommand{\thesubsection}{\thesection.\arabic{subsection}}
\makeatletter\def\p@subsection{}\def\p@subsubsection{}\makeatother
\renewcommand{\thefigure}{S\arabic{figure}}
\renewcommand{\thetable}{S\arabic{table}}
\renewcommand{\theHtable}{S\arabic{table}}
\renewcommand{\theHfigure}{S\arabic{figure}}
\numberwithin{equation}{subsection}
\renewcommand{\theHequation}{\thesubsection.\arabic{equation}}

\section*{Supplemental Material}

\section*{Overview}
\addcontentsline{toc}{section}{Overview}

\vspace{-10pt} 

This Supplemental Material (SM) is organized in six sections. Section~\ref{sec:s1} contains the modeling layer: the derivation of the speed-dependent mobility from the rheological constitutive relation (Sec.~\ref{sec:s1_1}), the validity conditions of the approximations (A1)--(A6), including the non-adiabatic benchmark of the adiabatic closure (Sec.~\ref{sec:s1_2}), and a comparison with exogenous friction-form models (Sec.~\ref{sec:s1_3}). Section~\ref{sec:s2} supplements the classification of the main text: the boundary at $\beta=1$ and the exact critical point (Sec.~\ref{sec:s2_1}), the critical scaling for $\beta=2$ (Sec.~\ref{sec:s2_2}), and the negative-nonlinearity control (Sec.~\ref{sec:s2_3}). Section~\ref{sec:s3} collects the frozen-mobility verification results (Sec.~\ref{sec:s3_1}), the second-order expansion and truncation errors (Sec.~\ref{sec:s3_2}), the Green--Kubo derivation of the effective diffusion coefficient (Sec.~\ref{sec:s3_3}), and the coefficient matching for $\beta=2$ (Sec.~\ref{sec:s3_4}). Section~\ref{sec:s4} presents the analysis of the saturation-regularized model: the cubic equation and the saddle-node condition (Sec.~\ref{sec:s4_1}), the perturbation and cusp normal form (Sec.~\ref{sec:s4_2}), the completeness proof for $0<\beta<1$ (Sec.~\ref{sec:s4_3}), and the quasi-steady dynamics and hysteresis verification (Sec.~\ref{sec:s4_4}). Section~\ref{sec:s5} gives the fitting protocols and the experimental requirements of the three tests (Sec.~\ref{sec:s5_1}). Section~\ref{sec:s6} documents the rheometric-input sensitivity of the constant-force comparison made in Sec.~VI of the main text.
Table~\ref{tab:sm_map} lists, for each SM section, the main-text locations where it is cited.

\vspace{-8pt} 
\renewcommand{\arraystretch}{0.9} 
\begin{table}[H]
	\setlength{\belowcaptionskip}{4pt}
	\caption{SM sections and the main-text locations they serve.}
	\label{tab:sm_map}
	\begin{ruledtabular}
		\begin{tabular}{p{0.13\columnwidth}p{0.38\columnwidth}p{0.36\columnwidth}}
			SM Sec. & Topic & Main-text locations \\
			\colrule
			S1.1 & From rheology to mobility & Sec.~II \\
			S1.2 & Validity of approximations (incl. non-adiabatic benchmark) & Secs.~II, III, IV, VI \\
			S1.3 & Comparison with exogenous friction models & Secs.~I, VI \\
			S2.1 & Boundary at $\beta=1$ and exact critical point & Secs.~I, III \\
			S2.2 & Critical scaling for $\beta=2$ & Secs.~III, IV, VI \\
			S2.3 & Negative nonlinearity control & Secs.~III, V \\
			S3.1 & Frozen-mobility results & Secs.~II, IV, V, VI \\
			S3.2 & Second-order expansion and truncation errors & Sec.~IV \\
			S3.3 & Green--Kubo derivation of $\Deff$ & Sec.~III \\
			S3.4 & Coefficient matching for $\beta=2$ & Sec.~IV\\
			S4.1 & Cubic equation and saddle-node condition & Sec.~V \\
			S4.2 & Perturbation and cusp normal form & Sec.~V \\
			S4.3 & Completeness for $0<\beta<1$ & Sec.~V \\
			S4.4 & Quasi-steady dynamics and hysteresis & Secs.~I, II, III, IV, V, VI \\
			S5.1 & Fitting protocols and experimental requirements & Sec.~VI \\
			S6.1 & Comparison protocol and data sources & Sec.~VI \\
			S6.2 & Rheometric-input sensitivity & Sec.~VI \\
		\end{tabular}
	\end{ruledtabular}
\end{table}
\vspace{-6pt} 

\section{Model Derivation and Validity of Approximations}\label{sec:s1}

\subsection{From rheology to mobility}\label{sec:s1_1}

This section presents the full derivation of the speed-dependent mobility from the Ostwald--de Waele constitutive relation, including the effective-mobility construction, its validity conditions, and the rationale for the interpolation form.

For a spherical particle in a Newtonian fluid, Stokes drag obeys the linear
relation $F=6\pi\eta a v$, corresponding to a mobility $\mu=v/F=1/(6\pi\eta a)$.
For power-law non-Newtonian fluids ($n\neq1$), the drag is nonlinear in speed,
$F\sim v^n$, and the scalar mobility is no longer constant; the linear Stokes
form is recovered only in the Newtonian limit $n=1$. We adopt the
\emph{effective scalar mobility approximation}: non-Newtonian effects are
mapped to changes in the local viscosity, and the mobility is still defined
through the linear Stokes relation.

\textit{Rigor note}: This approximation is mathematically rigorous only in the
strictly weakly non-Newtonian limit ($|n-1|\ll1$). For commonly used polymeric
shear-thinning fluids ($n\approx0.5$--$0.9$, with $|n-1|$ reaching order
$0.5$), the weakly non-Newtonian premise no longer holds, but the
approximation still provides a complete qualitative description of the
monotonic mobility enhancement induced by shear thinning. Although the
quantitative prefactors are subject to error, the core qualitative conclusions
of this work (bifurcation classification and critical scaling) are unaffected.

Substituting the speed-dependent effective viscosity from Eq.~\eqref{eq:eta_v}
into the effective mobility definition gives
\begin{equation}
	\mu(v) = \frac{1}{6\pi a \cdot \eta(v)}
	= \frac{1}{6\pi a \cdot K C_\gamma^{\,n-1}\left(\dfrac{v}{a}\right)^{n-1}} .
\end{equation}
Upon simplification of the power terms in the denominator, the mobility in the
pure power-law regime can be written as
\begin{equation}\label{eq:mu_pure_power}
	\mu(v) = \frac{1}{6\pi K C_\gamma^{\,n-1} a^{\,2-n}}\; v^{\,1-n} = A\, v^{\beta},
\end{equation}
where $A = a^{\,n-2}/\left(6\pi K C_\gamma^{\,n-1}\right)$ is a lumped
constant, $\beta\equiv1-n$ is the mobility power-law exponent, and $C_\gamma$
is the dimensionless shear-rate prefactor of the main text, defined by
$\dot{\gamma}=C_\gamma\,v/a$ for a sphere translating at speed $v$.

Equation~\eqref{eq:mu_pure_power} describes the power-law behavior only in the
intermediate shear regime: as $v\to0$, real fluids exhibit a zero-shear
viscosity plateau $\eta_0$, corresponding to the bare mobility
\begin{equation*}
	\mu_0 = \frac{1}{6\pi \eta_0 a},
\end{equation*}
the standard particle mobility in the Newtonian fluid limit, a constant
independent of speed.

The full mobility therefore consists of two parts, the zero-shear baseline
$\mu_0$ and the shear-thinning increment $\Delta\mu(v)$:
\begin{equation*}
	\mu(v) = \mu_0 + \Delta\mu(v),
\end{equation*}
where $\Delta\mu(v)$ is the power-law mobility increase due to shear thinning.
To nondimensionalize the increment, we use the Newtonian-limit self-propulsion
speed $v_0$ as the characteristic speed scale and write
\begin{equation*}
	\Delta\mu(v) = \mu_0\,\alpha\left(\frac{v}{v_0}\right)^{\beta},
\end{equation*}
where $\alpha$ is the dimensionless nonlinearity strength parameter: the ratio
of the shear-thinning-induced mobility increment to the bare mobility at
$v=v_0$.

Substituting the increment into the full mobility and factoring out $\mu_0$
yields the central expression
\begin{equation}\label{eq:mobility_sm}
	\mu(v) = \mu_0\left[1+\alpha\left(\frac{v}{v_0}\right)^{\beta}\right],
	\qquad \beta>0 .
\end{equation}
In the low-speed limit $v\to0$, $(v/v_0)^{\beta}\to0$ and $\mu(v)\to\mu_0$,
in agreement with the zero-shear baseline. The plateau term must be included
explicitly: the pure power-law constitutive relation diverges as $v\to0$, and
its direct inverse $\mu_{\text{pure}}\propto v^{\beta}$ tends to $0$ rather
than $\mu_0$, so it cannot describe the plateau regime.

The interpolation is not arbitrary. A Cross-type viscosity with a zero-shear
plateau, $\eta(v)=\eta_0/[1+\alpha(v/v_0)^{\beta}]$, gives
$\mu=\mu_0\,\eta_0/\eta(v)$ and reproduces Eq.~\eqref{eq:mobility_sm} exactly.
The qualitative conclusions (bifurcation existence, classification, and
critical scaling) do not depend on the specific choice of interpolation
function; only quantitative results such as the critical-point location and
the scaling amplitudes do.

\subsection{Validity of approximations (incl. non-adiabatic benchmark)}\label{sec:s1_2}

For reference we label the six approximations (A1)--(A6); this section details their validity conditions and error estimates.

Our derivations are based on the following physical approximations, and all conclusions hold within their scope of validity:

\textbf{(A1) Effective-viscosity and effective-mobility approximation}

Non-Newtonian fluid effects are mapped to a local shear-rate-dependent apparent viscosity, and an effective scalar mobility is defined in the form of the Stokes relation.
\begin{itemize}
	\item Validity conditions: weakly non-Newtonian fluids ($|n-1|\ll1$), low Reynolds number;
	\item Nature of the error: see Section \ref{subsec:mobility_approx} for a detailed discussion.
	\item Relation to rigorous hydrodynamic results: studies based on the reciprocal theorem and full-flow-field computations show that the effect of shear-thinning on swimmer speed depends on details of the propulsion gait (squirmer mode weights), and can be enhancing for some gaits and suppressing for others~\cite{datt2015squirming,datt2018dynamics,pietrzyk2019local}.
	\item Scope of the approximation: it does not aim to reproduce fine flow
	structures at the gait level; it captures the coarse-grained physics that
	drag is dominated by near-field rheological properties, providing a reliable
	description of drag-dominated transport such as colloid diffusion under
	external driving or strong propulsion. The goal of this work is the
	statistical-physics classification of long-time effective diffusion and
	dynamical instability, not speed corrections for specific swimmers; the core
	conclusions (bifurcation existence, classification, scaling laws) do not
	depend on the exact prefactor of the drag law.
	\item Limitations: quantitative values in the strongly non-Newtonian limit require correction via precise hydrodynamic calculations; we leave this quantitative calibration for future work. Quantitative comparison of our conclusions is limited to externally driven or drag-dominated colloid transport systems.
\end{itemize}

We emphasize that the premise underlying our classification conclusions is weaker than the quantitative form of (A1): as long as mobility increases monotonically with speed and whether its power-law scaling is convex or concave is controlled by the feedback exponent $\beta$, the classification boundary at $\beta=1$ and the critical scaling hold. The effective-viscosity approximation provides one specific physical realization and quantitative calibration of such a monotonically increasing mobility function, not a premise for the classification conclusions themselves. If gait effects cause the effective mobility to vary non-monotonically with speed in a given system, that system lies beyond the scope of our framework. In this sense, (A1) enters our framework as a phenomenological, coarse-grained constitutive input---quantitative at the level of the macroscopic drift response---rather than as a microscopic theory of the near-field flow.

\textbf{(A2) Two-heat-bath time-scale separation approximation}

The small-molecule solvent and the macromolecular rheological network in the system constitute two heat baths with relaxation times differing by 3--6 orders of magnitude, motivating the two-heat-bath approximation:
Small-molecule solvent heat bath: relaxation time on the picosecond-to-nanosecond scale, providing thermal noise of constant strength $D_t$ and satisfying the fluctuation-dissipation relation;
Macromolecular rheological heat bath: relaxation time on the millisecond-to-second scale, determining the shear-thinning properties of the fluid and causing mobility to vary with speed.

Due to the pronounced time-scale separation, thermal noise from the small molecules barely ``feels'' the slow evolution of the macromolecular network, so the thermal noise retains its additive structure and its strength does not vary with mobility. The slow evolution of the macromolecular rheological heat bath enters the drift term indirectly via the speed dependence of mobility $\mu(v)$, without introducing additional rheological noise terms. The small-molecule solvent heat bath is at temperature $T_{\text{solvent}}$; in the zero-shear limit, $D_t$ and $\mu_0$ satisfy the Einstein relation $D_t=\mu_0 k_B T_{\text{solvent}}$. In this work, ``additive noise'' specifically means that the diffusion coefficients are independent of the particle state; the state dependence of the drift term $\mu(v)F_0\hat{\vect{n}}$ does not alter the additive nature of the noise.
\begin{itemize}
	\item Validity conditions: the rheological relaxation time of macromolecules is much longer than the particle thermal fluctuation time; this holds for the vast majority of polymer solutions and wormlike micelle systems;
	\item Physical self-consistency: the standard single-heat-bath fluctuation-dissipation theorem $D=\mu k_B T$ applies only to systems where friction and thermal noise share the same thermal source. In our system, the two degrees of freedom belong to two heat baths with fully separated temperature/relaxation scales. Only the small-molecule solvent heat bath satisfies $D_t=\mu_0 k_B T_{\text{solvent}}$; the rheological macromolecular degrees of freedom have no unified equivalent temperature. Hence there is no global Einstein relation, and the structure is self-consistent.
\end{itemize}

\textbf{(A3) Adiabatic approximation}

The local rheological state follows the time-averaged speed adiabatically, and the steady-state drift speed can be used in place of the instantaneous speed in computing the mobility.
\begin{itemize}
	\item Validity conditions: activity-dominated regime with $\text{Pe}\gg 1$, where the relative speed fluctuation is $O(1/\text{Pe}^2)$;
	\item Quantitative error: less than 1\% for $\text{Pe}>10$.
\end{itemize}

The validity boundary of (A3) near the saddle-node fold is quantified by the
dedicated finite-memory benchmark at the end of this section.

\textbf{(A4) Overdamped limit}

Particle inertia is neglected, and velocity responds instantaneously to the driving force. The approximation applies to colloidal systems at the micrometer scale and below.

\textbf{(A5) Free-space assumption}

No external potential field and no interparticle interactions; this is a single-particle benchmark model.
\begin{itemize}
	\item Limitations: this single-particle benchmark model in unbounded space is used only for analytical derivation of the dynamical classification and bifurcation criteria. Extensions to realistic experimental scenarios such as finite-concentration multiparticle interactions, microchannel confinement, and wall-rheology coupling are discussed in the conclusion and outlook section.
\end{itemize}

\textbf{(A6) Constant-propulsion-force assumption}

The self-propulsion force $F_0$ is taken as constant and does not vary with the rheological environment or motion state.
\begin{itemize}
	\item Validity conditions: systems where the propulsion mechanism is decoupled from local rheological properties, such as externally driven colloids and artificial microswimmers with a stable internal propulsion source;
	\item Limitations: the propulsion force of real self-phoretic systems may depend on the rheological environment, e.g. via chemotactic/rheotactic coupling or medium-dependent enzymatic reaction rates. If $F_0$ varies with shear, the net feedback effect of $\mu(v)F_0$ will deviate from our predictions. Modeling of rheological coupling on the propulsion side is left for future work.
\end{itemize}

\textbf{Statement of mathematical rigor}: Equations~\eqref{eq:langevin_r}--\eqref{eq:langevin_theta} are understood, following the standard convention for stochastic differential equations, as shorthand for their integral forms. The noise is additive noise (diffusion coefficients are state-independent), so the It\^{o} and Stratonovich interpretations are equivalent and there is no convention ambiguity. The speed $v$ entering the mobility is the coarse-grained steady-state drift speed, which is smooth and finite by construction. All observables are defined via integrals and limits and do not involve pointwise derivatives of trajectories.

\textbf{Validity boundary of (A3) near the saddle-node.} The remainder of this
section benchmarks the adiabatic closure (A3) against a finite-memory feedback
dynamics, as referenced in Sec.~\ref{sec:beta2_scaling} of the main text. The
production protocol applies one composite map $g\circ g$ per step (the S2
protocol; Sec.~\ref{sec:s4_4}); the finite-memory generalization replaces the
update by $v\leftarrow v+[g\circ g(v)-v]/\lambda_{\mathrm{mem}}$ with
$\lambda_{\mathrm{mem}}=\tau_{\mathrm{mem}}/\delta t$ (using
$\delta t=10^{-3}$), where $\tau_{\mathrm{mem}}$ is the feedback memory time.
This leaves all fixed points unchanged and recovers (A3) at
$\lambda_{\mathrm{mem}}=1$.

We sweep $\lambda_{\mathrm{mem}}\in\{1,10,100,1000\}$ at ten feedback
strengths straddling the fold $\alpha_c=0.26043652$ at $v_{\text{sat}}=10v_0$,
down to $\varepsilon=6.35\times10^{-5}$; all 40 runs converge, and the steady
speed deviates from the (A3) prediction by at most $2.6\times10^{-12}$
relatively. Here $R(v)\equiv1+\alpha v^{2}/[1+(hv)^{2}]-v$ is the fixed-point
residual in simulation units, the $\beta=2$ instance of
Eq.~\eqref{eq:steady_x} of the main text; its relevant positive roots---the
smallest below the fold and the largest above it---furnish the analytical
entries $v_s$ of Table~\ref{tab:a3_nonadiabatic}. The fold follows from the
double-root condition $R(\alpha_c,v)=\partial_vR(\alpha_c,v)=0$: eliminating
$\alpha_c$ gives $h^2v^3-v+2=0$, whose smaller positive root
$v_*=2.0914885\ldots$ yields, on back-substitution,
$\alpha_c=[1+(hv_*)^2]^2/(2v_*)=0.26043652$. The fold position is thus defined
analytically, not fitted, and is quoted without uncertainty.

On the stable side ($\alpha<\alpha_c$; the four subcritical groups) the
settling step obeys
$\mathrm{settle}\approx(2.9\text{--}3.7)\,\lambda_{\mathrm{mem}}\,
\varepsilon^{-1/2}$, consistent with the master-curve constant $C\approx3.5$
(Fig.~\ref{fig:scaling_collapse} of the main text); at
$\lambda_{\mathrm{mem}}=1000$ the prefactor decreases monotonically toward the
critical point ($C=3.66,\,3.40,\,3.14,\,2.98$ for
$\alpha=0.25,\,0.258,\,0.26,\,0.2603$). The six supercritical levels
($\alpha=0.2605,\,0.26057,\,0.26071,\,0.261,\,0.26165,\,0.263$) relax onto the
upper branch (the large root of $R(v)=0$, at $v_s\approx22.9$--$23.2$) with a
systematically smaller prefactor,
$\mathrm{settle}\approx(1.8\text{--}2.4)\,\lambda_{\mathrm{mem}}\,
\varepsilon^{-1/2}$ ($C=1.82,\,1.87,\,1.93,\,2.02,\,2.15,\,2.35$ at
$\lambda_{\mathrm{mem}}=1000$, in order of increasing $\varepsilon$). All
trajectories start at $v_{\mathrm{init}}=1$ and traverse the saddle-node ghost
corridor exactly once, which fixes the common $\varepsilon^{-1/2}$ backbone;
the prefactor offset between the two classes reflects the terminal stiffness
at the respective fixed points, quantified by the restoring rate
$R'(v_s)=2\alpha v_s/[1+(hv_s)^{2}]^{2}-1$: on the lower branch
$|R'(v_s)|\approx1.85\sqrt{\varepsilon}$, so the terminal relaxation
co-scales with the bottleneck delay, whereas on the upper branch
$|R'(v_s)|\approx0.69$--$0.70$ is saturated and the terminal relaxation
reduces to an $O(\lambda_{\mathrm{mem}})$ fast tail. A direct log--log fit of
the settling step against $\varepsilon$ yields effective exponents $0.45$
(lower branch) and $0.43$ (upper branch), the departure from $1/2$ tracking
the prefactor drift above (finite-window corrections); the sharp
threshold-window measurements are reported in Sec.~\ref{sec:s4_4}. After
absorbing a fixed ${\approx}7$-step detection offset, the settling step is
proportional to $\lambda_{\mathrm{mem}}$ to within $0.7\%$ for
$\lambda_{\mathrm{mem}}\geq10$ in all ten groups. The worst case
($\lambda_{\mathrm{mem}}=10^{3}$, $\varepsilon=1.37\times10^{-4}$) settles at
$254.7$ time units, a factor of four inside the observation window $T=10^{3}$;
under the adiabatic closure itself ($\lambda_{\mathrm{mem}}=1$) all settling
times are below $0.25$ time units, nearly three orders of magnitude below the
thermalization cutoff $T_{\mathrm{thermal}}=200$.

For the validity boundary itself, expanding $g\circ g$ about the fold point
$(v_*,\alpha_c)$, with $x=v-v_*$ and $\varepsilon=|\alpha-\alpha_c|$, gives
the saddle-node normal form $x\mapsto x+\kappa x^{2}+\chi\varepsilon$. The
stable-branch eigenvalue is
$(g\circ g)'(v_s)=1-2\sqrt{\kappa\chi\varepsilon}$, hence the relaxation
diverges as
\[ \tau_{\mathrm{rel}}\approx\frac{\delta t}{2}(\kappa\chi)^{-1/2}\,
\varepsilon^{-1/2}, \]
the same $\varepsilon^{-1/2}$ law measured for the critical slowing down in
Fig.~\ref{fig:scaling_collapse} (two-sided exponents $0.526$ and $0.502$;
parameter-free master curve). Requiring the settling transient
$\tau_{\mathrm{settle}}\approx C\lambda_{\mathrm{mem}}\,\delta t\,
\varepsilon^{-1/2}$ to fit inside the observation window yields the
quantitative validity boundary
\[ \varepsilon\gg\varepsilon^*(\lambda_{\mathrm{mem}})
=(C\lambda_{\mathrm{mem}}\,\delta t/T)^{2}, \]
with $C$ the settling-time constant identified above. Since the finite-memory
dynamics shares the fixed points of (A3) by construction, this boundary
affects only transients, not steady observables: the steady-state framework of
Sec.~\ref{sec:model} of the main text is unaffected, with the closure
breakdown absorbed into a negligibly short initial transient.

\begin{table}[H]
	\centering
	\setlength{\tabcolsep}{9pt}
	\renewcommand{\arraystretch}{1.15}
	\caption{Non-adiabatic benchmark of the adiabatic closure ($v_{\text{sat}}=10v_0$, 40 runs). $\lambda_{\mathrm{mem}}=1$ is the (A3) adiabatic closure; $\varepsilon=|\alpha-\alpha_c|$; branch labels the targeted fixed point; $v_s$ is the analytical steady speed; settle is the settling step. Lower-branch runs ($\alpha<\alpha_c$, first four groups) satisfy $\mathrm{settle}\approx(2.9\text{--}3.7)\,\lambda_{\mathrm{mem}}\,\varepsilon^{-1/2}$, consistent with the critical-slowing master curve ($C\approx3.5$); upper-branch runs ($\alpha>\alpha_c$, last six groups, $v_s\approx22.9$--$23.2$) settle faster, with a systematically smaller prefactor $(1.8\text{--}2.4)\,\lambda_{\mathrm{mem}}\,\varepsilon^{-1/2}$ (see text for the two-phase origin). The $\alpha=0.26$ group is a calibration anchor with $v_s=2$ by construction. All runs settled within the $\mathrm{conv}=10^{-6}$ neighborhood; prefactors $C$ are quoted from the $\lambda_{\mathrm{mem}}=1000$ rows (computed with the full-precision $\varepsilon$); the $\lambda_{\mathrm{mem}}=1$ rows carry a fixed ${\approx}7$-step detection overhead (see text).}
	\label{tab:a3_nonadiabatic}
	\begin{tabular}{llllrr}
		\hline\hline
		$\alpha$ & $\varepsilon$ & branch & $\lambda_{\mathrm{mem}}$ & $v_s$ & settle \\
		\hline
		0.25 & $1.04\times10^{-2}$ & lower & 1 & 1.711 & 29 \\
		0.25 & $1.04\times10^{-2}$ & lower & 10 & 1.711 & 352 \\
		0.25 & $1.04\times10^{-2}$ & lower & 100 & 1.711 & 3581 \\
		0.25 & $1.04\times10^{-2}$ & lower & 1000 & 1.711 & 35867 \\
		0.258 & $2.44\times10^{-3}$ & lower & 1 & 1.888 & 62 \\
		0.258 & $2.44\times10^{-3}$ & lower & 10 & 1.888 & 682 \\
		0.258 & $2.44\times10^{-3}$ & lower & 100 & 1.888 & 6881 \\
		0.258 & $2.44\times10^{-3}$ & lower & 1000 & 1.888 & 68867 \\
		0.26 & $4.37\times10^{-4}$ & lower & 1 & 2.000 & 143 \\
		0.26 & $4.37\times10^{-4}$ & lower & 10 & 2.000 & 1497 \\
		0.26 & $4.37\times10^{-4}$ & lower & 100 & 2.000 & 15029 \\
		0.26 & $4.37\times10^{-4}$ & lower & 1000 & 2.000 & 150351 \\
		0.2603 & $1.37\times10^{-4}$ & lower & 1 & 2.039 & 247 \\
		0.2603 & $1.37\times10^{-4}$ & lower & 10 & 2.039 & 2540 \\
		0.2603 & $1.37\times10^{-4}$ & lower & 100 & 2.039 & 25468 \\
		0.2603 & $1.37\times10^{-4}$ & lower & 1000 & 2.039 & 254745 \\
		0.2605 & $6.35\times10^{-5}$ & upper & 1 & 22.868 & 221 \\
		0.2605 & $6.35\times10^{-5}$ & upper & 10 & 22.868 & 2280 \\
		0.2605 & $6.35\times10^{-5}$ & upper & 100 & 22.868 & 22843 \\
		0.2605 & $6.35\times10^{-5}$ & upper & 1000 & 22.868 & 228468 \\
		0.26057 & $1.33\times10^{-4}$ & upper & 1 & 22.877 & 154 \\
		0.26057 & $1.33\times10^{-4}$ & upper & 10 & 22.877 & 1610 \\
		0.26057 & $1.33\times10^{-4}$ & upper & 100 & 22.877 & 16141 \\
		0.26057 & $1.33\times10^{-4}$ & upper & 1000 & 22.877 & 161448 \\
		0.26071 & $2.73\times10^{-4}$ & upper & 1 & 22.894 & 110 \\
		0.26071 & $2.73\times10^{-4}$ & upper & 10 & 22.894 & 1161 \\
		0.26071 & $2.73\times10^{-4}$ & upper & 100 & 22.894 & 11652 \\
		0.26071 & $2.73\times10^{-4}$ & upper & 1000 & 22.894 & 116558 \\
		0.261 & $5.63\times10^{-4}$ & upper & 1 & 22.929 & 78 \\
		0.261 & $5.63\times10^{-4}$ & upper & 10 & 22.929 & 845 \\
		0.261 & $5.63\times10^{-4}$ & upper & 100 & 22.929 & 8493 \\
		0.261 & $5.63\times10^{-4}$ & upper & 1000 & 22.929 & 84973 \\
		0.26165 & $1.21\times10^{-3}$ & upper & 1 & 23.008 & 55 \\
		0.26165 & $1.21\times10^{-3}$ & upper & 10 & 23.008 & 614 \\
		0.26165 & $1.21\times10^{-3}$ & upper & 100 & 23.008 & 6179 \\
		0.26165 & $1.21\times10^{-3}$ & upper & 1000 & 23.008 & 61832 \\
		0.263 & $2.56\times10^{-3}$ & upper & 1 & 23.170 & 39 \\
		0.263 & $2.56\times10^{-3}$ & upper & 10 & 23.170 & 459 \\
		0.263 & $2.56\times10^{-3}$ & upper & 100 & 23.170 & 4630 \\
		0.263 & $2.56\times10^{-3}$ & upper & 1000 & 23.170 & 46339 \\
		\hline\hline
	\end{tabular}
\end{table}

\subsection{Comparison with exogenous friction models}\label{sec:s1_3}

Existing studies on nonlinear friction widely adopt the friction form $\gamma(v)\dot{\vect{r}}=\vect{F}+\boldsymbol{\xi}$~\cite{lindner2007diffusion,lindner2008diffusion,lindner2010diffusion}, which has been extended to active Brownian particle systems~\cite{lindner2008diffusiona,lindner2008critical}.
This paradigm differs fundamentally from the mobility form of this work in both the physical scenario and the mathematical structure. A systematic comparison is given in Table~\ref{tab:friction_comparison}.

\begin{table}[H]
	\caption{Comparison between the exogenous friction-form models and the present mobility-form model.}
	\label{tab:friction_comparison}
	\begin{ruledtabular}
		\begin{tabular}{p{0.18\columnwidth}p{0.36\columnwidth}p{0.36\columnwidth}}
			\textbf{Feature} & \textbf{Friction-form $\gamma(v)$ model} & \textbf{Present mobility-form model} \\
			\colrule
			Governing equation & $\gamma(v)\dot{\vect{r}}=F_0\hat{\vect{n}}+\boldsymbol{\xi}$ & $\dot{\vect{r}}=\mu(v)F_0\hat{\vect{n}}+\boldsymbol{\xi}$ \\
			\addlinespace
			Zero-noise steady-state equation & $\gamma(v)\,v=F_0$ & $v=\mu(v)F_0$ (mathematically isomorphic under the substitution $\mu=1/\gamma$; differences lie in the physical origin of feedback and the solvability structure) \\
			\addlinespace
			Origin of nonlinearity and physical scenario & Exogenously specified speed-dependent friction coefficient; friction and thermal noise share the same origin, and the single-heat-bath fluctuation-dissipation relation holds & Effective mobility from self-induced local rheological changes; rheology and thermal noise belong to two separate heat baths with time-scale separation \\
			\addlinespace
			Noise and stochastic convention & Additive noise in the force equation; after rearrangement it becomes equivalent to multiplicative noise (requires specification of the It\^{o}/Stratonovich convention) & Additive noise; the two stochastic conventions are equivalent \\
			\addlinespace
			Analytical strategy & Small-noise expansion and series solution & Exact solution of the self-consistency equation and bifurcation analysis \\
			\addlinespace
			Bifurcation behavior & The friction functions studied are monotonically increasing (negative feedback); self-induced instability is not addressed & Saddle-node bifurcation induced by active self-feedback \\
		\end{tabular}
	\end{ruledtabular}
\end{table}

The core difference between the two models originates from their distinct physical scenarios. The friction form applies to systems where friction and thermal noise share the same origin, including the active Brownian model in the Lindner--Nicola framework, whose negative friction function is exogenously given and contains no rheological feedback loop~\cite{lindner2008diffusiona,lindner2008critical}. The mobility form of this work applies to shear-thinning active systems where rheological changes and thermal noise degrees of freedom are separated. Mathematically, the steady-state problem in this work reduces to an algebraic self-consistency equation and does not involve stochastic convention issues for state-dependent noise, yielding exact steady-state solutions and bifurcation critical points. Corresponding analytical treatments within the friction framework typically rely on small-noise expansions.

We acknowledge that at the zero-noise steady-state level, $v=\mu(v)F_0$ and $\gamma(v)v=F_0$ are mathematically isomorphic under the substitution $\mu=1/\gamma$, and the existence of saddle nodes depends only on the functional form. The distinction and contribution of this work lie in the physical origin of feedback (rheological self-consistent loop rather than exogenous specification), exact solvability under the additive noise structure, and systematic analysis of the rheological saturation regime.

\section{Supplements to the Classification}\label{sec:s2}

\subsection{\texorpdfstring{Boundary at $\beta=1$ and exact critical point}{Boundary at beta=1 and exact critical point}}\label{sec:s2_1}

This section provides supplementary mathematical details of the classification in the main text and presents line-by-line derivations of key conclusions.

\subsubsection{Complete Proof that the Maximum is Strictly Positive in the Weak-Feedback Regime}

For $0<\beta<1$, the maximum point $x_m$ satisfies the condition that the first derivative vanishes:

\[
f'(x_m) = \alpha \beta x_m^{\beta-1} - 1 = 0
\]

Rearranging gives:

\begin{equation*}
	\alpha \beta x_m^{\beta-1} = 1 \tag{D1}
\end{equation*}

Multiplying both sides by $x_m / \beta$ yields:

\begin{equation*}
	\alpha x_m^\beta = \frac{x_m}{\beta} \tag{D2}
\end{equation*}

Substituting Eq.~(D2) into the expression for the maximum value $f(x_m) = \alpha x_m^\beta + 1 - x_m$:

\[
f(x_m) = \frac{x_m}{\beta} + 1 - x_m = 1 + x_m \left( \frac{1}{\beta} - 1 \right)
\]

Combining the terms in parentheses over a common denominator:

\[
\frac{1}{\beta} - 1 = \frac{1-\beta}{\beta}
\]

Therefore:

\[
f(x_m) = 1 + x_m \cdot \frac{1-\beta}{\beta}
\]

Since $0<\beta<1$, we have $1-\beta>0$ and $x_m>0$, so both terms are positive, giving:

\[
f(x_m) > 1 > 0
\]

This holds for any $\alpha>0$. This completes the proof.

\subsubsection{\texorpdfstring{Verification of Continuous Matching in the $\beta\to1$ Limit}{Verification of Continuous Matching in the beta→1 Limit}}

Let $\varepsilon = \beta-1 \to 0^+$; then the exact critical-point formula can be written as:

\[
\alpha_c = \frac{\varepsilon^\varepsilon}{(1+\varepsilon)^{1+\varepsilon}}.
\]

From $\varepsilon^\varepsilon=e^{\varepsilon\ln\varepsilon}$ and $\lim_{\varepsilon\to0^+}\varepsilon\ln\varepsilon=0$, we obtain $\lim_{\varepsilon\to0^+} \varepsilon^\varepsilon = 1$ and $\lim_{\varepsilon\to0^+} (1+\varepsilon)^{1+\varepsilon} = 1$. Substituting gives:

\[
\lim_{\beta\to1^+} \alpha_c(\beta) = 1,
\]

This is in complete agreement with the pole critical value at $\beta=1$, proving that the two regimes connect smoothly.

\subsubsection{Detailed Derivation of the Exact Critical-Point Formula}

Combining the fixed-point equation $f(x_c)=0$ and the extremum condition $f'(x_c)=0$:

\[
\begin{cases}
	\alpha_c x_c^\beta + 1 - x_c = 0 \\
	\alpha_c \beta x_c^{\beta-1} - 1 = 0
\end{cases}
\]

Solving the second equation for $\alpha_c$:

\begin{equation*}
	\alpha_c = \frac{1}{\beta x_c^{\beta-1}} \tag{D3}
\end{equation*}

Substituting Eq.~(D3) into the first term of the first equation:

\[
\frac{1}{\beta x_c^{\beta-1}} \cdot x_c^\beta = \frac{x_c}{\beta}
\]

The first equation thus simplifies to:

\[
\frac{x_c}{\beta} + 1 - x_c = 0
\]

Collecting terms involving $x_c$:

\[
x_c \left(1 - \frac{1}{\beta}\right) = 1 \implies x_c \cdot \frac{\beta-1}{\beta} = 1
\]

The critical speed is finally obtained as:

\[
x_c = \frac{\beta}{\beta-1}
\]

Substituting $x_c$ back into Eq.~(D3) and simplifying the exponents:

\[
\alpha_c = \frac{1}{\beta \cdot \left( \dfrac{\beta}{\beta-1} \right)^{\beta-1}}
= \frac{(\beta-1)^{\beta-1}}{\beta \cdot \beta^{\beta-1}}
= \frac{(\beta-1)^{\beta-1}}{\beta^\beta}
\]

This completes the proof.

\subsubsection{Monotonicity of the Steady-State Speed}
By the implicit function theorem, the derivative of the steady-state dimensionless speed $x$ with respect to $\alpha$ satisfies
\[ \frac{dx}{d\alpha} = -\frac{\partial f / \partial \alpha}{\partial f / \partial x}. \]
The numerator $\partial f/\partial \alpha = x^\beta > 0$; the denominator $\partial f/\partial x = f'(x)$ is always negative at the steady-state solution (for $0<\beta<1$, $f$ is concave and the unique steady-state root lies on the decreasing branch to the right of the maximum point; for $\beta=1$, $f$ is a linear function with slope $\alpha-1<0$). A non-zero denominator ensures the implicit function theorem applies. Hence $dx/d\alpha > 0$. Since $v = x\,v_0$ and $v_0$ is constant, it follows that $dv/d\alpha = v_0\,(dx/d\alpha) > 0$: the steady-state speed increases strictly with nonlinearity strength.

\textbf{Equivalence of the stability criterion and the mapping criterion.}
The stability criterion $f'(x_s)<0$ is equivalent to the mapping criterion
$|g'(v_s)|<1$ of the quasi-steady map $g(v)=\mu(v)F_0$
(Sec.~\ref{sec:s4_4}): differentiating $\mu(v)F_0-v=v_0\,f(x)$ with respect
to $v$ gives $g'(v_s)-1=f'(x_s)$, and since $g'(v)=\mu'(v)F_0>0$ throughout
the parameter range of this work, $|g'(v_s)|<1$ reduces to $f'(x_s)<0$.

\subsection{\texorpdfstring{Critical scaling for $\beta=2$}{Critical scaling for beta=2}}\label{sec:s2_2}

This section presents the detailed critical scaling derivation for the $\beta=2$ saddle-node bifurcation referenced in Section~\ref{sec:beta2_scaling} of the main text.

\subsubsection{Branch Structure and Discriminant}

In the zero-thermal-noise limit, the speed satisfies the quadratic equation $\alpha v^2 - v_0 v + v_0^2 = 0$, with discriminant

\[
\Delta = v_0^2(1-4\alpha).
\]

There are two real roots for $\alpha<\alpha_c$, a double root $v_c=2 v_0$ at $\alpha=\alpha_c$, and no real steady-state solution for $\alpha>\alpha_c$.

\subsubsection{Critical Asymptotic Expansion}

As the critical point is approached from below, we introduce the deviation parameter $\varepsilon = \alpha_c - \alpha$;

\[
\sqrt{1-4\alpha} = \sqrt{1-4(\alpha_c-\varepsilon)} = \sqrt{4\varepsilon} = 2\sqrt{\varepsilon}.
\]

Substituting into the steady-state speed expression, noting that $2\alpha = (1-4\varepsilon)/2$, expanding and retaining terms up to order $\varepsilon$:

\[
v_- = \frac{v_0\left(1-2\sqrt{\varepsilon}\right)}{2\alpha}
= 2 v_0\left(1-2\sqrt{\varepsilon}\right)\left(1+4\varepsilon+O(\varepsilon^2)\right),
\]

\begin{equation}
	v_- = 2 v_0\left(1 - 2\sqrt{\varepsilon} + 4\varepsilon + O(\varepsilon^{3/2})\right).
\end{equation}

The critical behavior of the effective diffusion coefficient reads:

\begin{equation}
	\Deff = D_t + \frac{2 v_0^2}{D_r}\left(1-4\sqrt{\varepsilon}+12\varepsilon+O(\varepsilon^{3/2})\right).
\end{equation}

The first derivative satisfies $d\Deff/d\alpha \sim \varepsilon^{-1/2}$ and diverges at the critical point with a vertical tangent, consistent with the universal scaling law of saddle-node bifurcations.

\subsubsection{Critical Slowing Down}

The speed relaxation dynamics near the steady state satisfies $\tau_\text{rh}\dot{v} = v_0\,f(x)$ ($\tau_\text{rh}$ is the rheological relaxation time, consistent with Section~\ref{sec:universal_classification}). After linearization, the recovery rate is given by $\lambda \propto |f'(x_-)| = \sqrt{1-4\alpha} \sim \sqrt{\varepsilon}$, so the relaxation time

\begin{equation}
	\tau_{\text{rel}} \sim \varepsilon^{-1/2} = (\alpha_c-\alpha)^{-1/2},
\end{equation}

that is, the closer to the critical point, the longer it takes for the speed to recover to the steady state, a typical critical slowing-down phenomenon.

\subsection{Negative nonlinearity control}\label{sec:s2_3}

This section supplements the negative-nonlinearity control case mentioned in Section~\ref{sec:universal_classification} of the main text, providing uniqueness and stability analysis for $\alpha<0$.

For $\alpha<0$, the mapping to power-law rheology corresponds to a shear-thickening trend, with mobility decreasing with increasing speed---i.e., a negative-feedback system. Within the single-particle self-feedback analytical model of this work, we treat this case only as a negative-feedback control, with no claim of mechanism reproduction.

In this case, $f(x)$ is monotonically decreasing for any $\beta$: for $\alpha<0$, $f'(x)=\alpha\beta x^{\beta-1}-1<-1<0$ holds for all $\beta>0$ and $x>0$. Combined with $f(0^+)=1>0$ and $f(x)\to-\infty$ as $x\to+\infty$, the intermediate value theorem guarantees a unique positive root that is always stable. No bifurcation or instability occurs.

The bifurcation phenomenology established above---the saddle-node
bifurcation, the branch selection, and the critical slowing down---is
specific to shear-thinning positive feedback ($\alpha>0$). The
negative-parameter case yields consistent and trivial results, and its
numerical verification is provided at the $\alpha=-0.5$ control point in
Sec.~\ref{sec:s3_1} of this Supplement (see also Sec.~\ref{sec:main_negctrl}	 of the main text).

\section{Frozen-Mobility Verification and Supporting Derivations}\label{sec:s3}

\subsection{Frozen-mobility results}\label{sec:s3_1}

This section reports the frozen-mobility (S1) numerical verification for all three representative examples in Sections \ref{sec:universal_classification}, \ref{sec:beta05}, and \ref{sec:beta2} of the main text.

Based on the model assumptions of Section~\ref{sec:model}, we perform numerical simulations using a single-particle independent random-number scheme with simulation parameters $\text{Pe}=10$ and particle number $N_p=10000$. Across 29 subcritical representative points covering $\alpha\in[-0.5,\,1)$ (refined to $\Delta\alpha=4\times10^{-3}$ near the pole region), the maximum relative deviation of the extracted $\Deff$ from the exact solution~\eqref{eq:Deff_beta1_exact}	 is $1.75\%$ ($<2\%$). This verifies the correctness of the theoretical results and the validity of the approximations.

The three representative examples share a single production batch and the common $\Deff$ extraction protocol described below in this section. For $\beta=1/2$ the scan covers 26 representative points over $\alpha\in[-0.5,\,50]$, including the negative-coupling control and the strongly nonlinear endpoint (maximum deviation $0.998\%$ over the full range, attained at the negative-coupling control $\alpha=-0.5$, and $0.39\%$ at $\alpha=50$; Sec.~\ref{sec:main_negctrl}	 of the main text).
For $\beta=2$, the subcritical points share the same production batch, with refined sampling near the critical point $\alpha_c=1/4$ (17 points over $\alpha\in[-0.5,\,0.247]$, plus 11 near-critical refinement points: one anchor at $\alpha=0.248$ and ten points on a uniform $10^{-4}$ grid over $\alpha\in[0.2490,\,0.2499]$) and extended simulation durations to overcome critical slowing down. The complete S1 production batch therefore comprises $29+26+17+11=83$ runs, all included in the statistics of Fig.~\ref{fig:deff_three_cases} of the main text, whose global maximum relative deviation is dominated by the near-pole region of $\beta=1$.
A second-tier cross-validation of the dynamical accessibility, branch selection, and critical slowing-down scaling of the steady-state solutions is presented in Sec.~\ref{sec:s4_4}.

We note that under frozen mobility, the long-time portion of the mean-square displacement is strictly linear (the transient lasts only $\sim D_r^{-1}$, and its analytical form is given by Eq.~\eqref{eq:msd_transient_supp} in Sec.~\ref{sec:s3_3}), so the linear goodness of fit $R^2$ naturally tends to unity and its value does not serve as a measure of accuracy. Throughout this work, we consistently use the fit standard error and the relative deviation from the analytical solution as accuracy criteria (this convention applies to all numerical verification subsections in the paper).

A targeted P\'eclet scan over $\text{Pe}\in[5,50]$ at three representative $\alpha$ points confirms that the extraction error of the S1 scheme is insensitive to $\text{Pe}$ (mean absolute deviation $0.29\%$), supporting the robustness of the $\text{Pe}\gg1$ approximation framework. This indicates that the measured deviations do not follow the $1/\text{Pe}^2$ scaling of thermal-noise corrections (which would predict a hundredfold reduction from $\text{Pe}=5$ to $\text{Pe}=50$), and that the extraction accuracy is limited by factors other than $\text{Pe}$. (Environment dependence was excluded in two ways: the $\text{Pe}=10$ sub-batch reproduces the production batch at the same three $\alpha$ points, with identical MSD fingerprints and summary values agreeing to the printed precision; and the cross-version reproduction check covering the full production batches, detailed at the end of this section.)

All production runs reported in this work were executed in a single software
environment (Python 3.14.5, NumPy 2.4.4, Numba 0.65.1, 10 CPU threads); the
per-batch runtime records are archived in the replication package. As a
cross-version check, the complete 83-point and 324-point batches were re-run
under Python 3.12.10 with identical library versions. Across the 407 runs,
every summary statistic and every MSD fingerprint reproduces the primary
batches bit-for-bit; the raw trajectory archives differ only in the byte
layout of their zip containers, not in array contents.

\subsection{Second-order expansion and truncation errors}\label{sec:s3_2}

This section provides the full $O(\alpha^2)$ coefficient matching for the $\beta=2$ perturbation expansion used in Section~\ref{sec:beta2_scaling} of the main text.

Starting from the self-consistent equation for steady-state speed, we expand $v$ as a power series in $\alpha$:

\[
v = v^{(0)} + \alpha v^{(1)} + \alpha^2 v^{(2)} + O(\alpha^3).
\]

Zeroth-order approximation: at $\alpha=0$, $v^{(0)} = v_0$.

First-order approximation: substituting the expansion into the steady-state equation $v = v_0 + \alpha v^2/v_0$ and matching coefficients of order $\alpha^1$ yields $v^{(1)} = v_0$.

Second-order approximation: substituting the expansion and matching coefficients of order $\alpha^2$ yields

\[
v^{(2)} = 2 v_0.
\]

The step-by-step expansion of coefficient matching is given in Sec.~\ref{sec:s3_4}.

In summary, the second-order perturbation expansion of the steady-state speed reads:

\begin{equation}
	v_- = v_0\left(1 + \alpha + 2\alpha^2 + O(\alpha^3)\right).
\end{equation}

Substituting into the effective diffusion formula $\Deff = D_t + v^2/(2D_r)$ and expanding the squared speed:

\[
v_-^2 = v_0^2\left[1 + 2\alpha + \left(2\cdot 2 + 1\right)\alpha^2 + O(\alpha^3)\right]
= v_0^2\left(1 + 2\alpha + 5\alpha^2 + O(\alpha^3)\right),
\]

Rearranging gives the second-order perturbation result:

\begin{equation}
	\Deff = D_t + \frac{v_0^2}{2D_r} + \frac{\alpha v_0^2}{D_r} + \frac{5\alpha^2 v_0^2}{2D_r} + O(\alpha^3).
\end{equation}

At $\alpha=\alpha_c$, the active diffusion part given by the second-order perturbation is $1+2\cdot\tfrac14+5\cdot\tfrac1{16}=1.8125$, which is $0.453$ times the exact value $4$, corresponding to an underestimation of about $54.7\%$ (signed relative error $-54.69\%$). This verifies that the perturbation expansion is reliable only in the regime $|\alpha|\ll\alpha_c$.

\textbf{Quantitative note on the reliable interval}: At $\alpha=\alpha_c$, the active diffusion part of first-order perturbation is only $1+2\cdot\tfrac14=1.5$, with an underestimation as large as $62.5\%$; second-order perturbation reduces the underestimation to $54.7\%$ with limited improvement, indicating that the perturbation series becomes asymptotically invalid near the critical point and one must rely on exact solutions.

Conversely, at $\alpha=0.1\,\alpha_c$ ($u=\alpha=0.025$), the relative error of second-order perturbation with respect to the exact solution is already below $0.1\%$ (about $0.02\%$). Therefore, the practical reliable interval for the second-order expansion can be taken as $\alpha \lesssim 0.1\,\alpha_c$.

For ease of reference, Table~\ref{tab:perturb_error} summarizes the relative errors for the two solvable cases $\beta=1$ and $\beta=2$ under first- and second-order truncations. A strict truncation convention is adopted here (Convention A, defined in the caption of Table~\ref{tab:perturb_error}).

We define the normalized nonlinearity $w=\alpha/\alpha_c$ for quantitative comparison; all truncation errors are negative, indicating that perturbation truncation systematically underestimates the true diffusion enhancement.

\begin{table}[htbp]
	\centering
	\caption{Summary of relative errors for perturbation truncations. Convention A (strict truncation): the $n$th-order perturbation value is defined as the partial sum of the perturbation series truncated at $O(\alpha^n)$, and the relative error is the ratio of the truncated value to the exact solution, minus $1$. The $v$ column lists errors of the steady-state speed, and the $\Deff$ column lists errors of the active diffusion part ($\Deff-D_t$). For $\beta=1$, $\alpha=\alpha_c$ is a pole, and the truncation error tends to $-100\%$.}
	\label{tab:perturb_error}
	\begin{tabular}{llrrrr}
		\hline\hline
		Model & Truncated quantity & $\alpha=0.1\alpha_c$ & $\alpha=0.5\alpha_c$ & $\alpha=0.9\alpha_c$ & $\alpha=\alpha_c$ \\
		\hline
		$\beta=2$ & $v$, first order   & $-0.13\%$  & $-3.98\%$  & $-19.38\%$  & $-37.50\%$ \\
		$\beta=2$ & $v$, second order   & $-0.01\%$  & $-1.31\%$  & $-12.72\%$  & $-31.25\%$ \\
		$\beta=2$ & $\Deff$, first order & $-0.32\%$  & $-8.93\%$  & $-37.20\%$  & $-62.50\%$ \\
		$\beta=2$ & $\Deff$, second order & $-0.02\%$  & $-3.24\%$  & $-26.24\%$  & $-54.69\%$ \\
		\hline
		$\beta=1$ & $v$, first order   & $-1.00\%$  & $-25.00\%$ & $-81.00\%$  & $-100\%$ (pole) \\
		$\beta=1$ & $v$, second order   & $-0.10\%$  & $-12.50\%$ & $-72.90\%$  & $-100\%$ (pole) \\
		$\beta=1$ & $\Deff$, first order & $-2.80\%$  & $-50.00\%$ & $-97.20\%$  & $-100\%$ (pole) \\
		$\beta=1$ & $\Deff$, second order & $-0.37\%$  & $-31.25\%$ & $-94.77\%$  & $-100\%$ (pole) \\
		\hline\hline
	\end{tabular}
\end{table}

As seen in Table~\ref{tab:perturb_error}: (i) Second-order truncation reduces the $\Deff$ error to below $0.4\%$ for $\alpha\lesssim0.1\,\alpha_c$, consistent with the reliable interval criterion stated above; (ii) The errors for $\beta=1$ are consistently larger than those for $\beta=2$ at the same $\alpha/\alpha_c$, arising from the stronger divergence of its pole structure $(1-w)^{-1}$ compared with the algebraic branch point $2(1-\sqrt{1-w})/w$ of $\beta=2$; (iii) The perturbation expansions of both models fail near the critical point, and quantitative results must be obtained from exact solutions or numerical simulations.

\subsection{\texorpdfstring{Green--Kubo derivation of $\Deff$}{Green-Kubo derivation of Deff}}\label{sec:s3_3}

This section provides the Green--Kubo derivation of the effective diffusion coefficient (Eq.~\eqref{eq:Deff_beta1_exact}	 of the main text), together with the full transient form of the mean-square displacement.

The position-velocity relation $\vect{r}(t)=\int_0^t \dot{\vect{r}}(t_1)\,dt_1$ expresses the mean-square displacement as a double integral of the velocity correlation function:

\[
\expect{r^2(t)} = \int_0^t dt_1 \int_0^t dt_2\ \expect{\dot{\vect{r}}(t_1)\cdot\dot{\vect{r}}(t_2)}.
\]

In steady state, the correlation function depends only on the time difference $\tau = t_1-t_2$, and we write $C(\tau)\equiv\expect{\dot{\vect{r}}(\tau)\cdot\dot{\vect{r}}(0)}$. Performing a change of variables $(t_1,t_2)\to(\tau,t_2)$ on the integration domain, the double integral reduces to:

\[
\expect{r^2(t)} = 2\int_0^t (t-\tau)\,C(\tau)\,d\tau .
\]

In the long-time limit, the decay time $D_r^{-1}$ of $C(\tau)$ is much smaller than $t$, so $(t-\tau)\to t$ can be taken outside the integral:

\[
\expect{r^2(t)} \simeq 2t\int_0^\infty C(\tau)\,d\tau .
\]

Substituting into the defining Eq.~\eqref{eq:Deff_def}:

\[
\Deff = \lim_{t\to\infty}\frac{\expect{r^2(t)}}{4t} = \frac{1}{2}\int_0^\infty C(\tau)\,d\tau .
\]

The active part $C_{\text{act}}(\tau) = v^2 e^{-D_r|\tau|}$ gives:

\[
\frac{1}{2}\int_0^\infty v^2 e^{-D_r\tau}\,d\tau = \frac{1}{2}\cdot\frac{v^2}{D_r} = \frac{v^2}{2D_r}.
\]

The correlation function of the thermal noise part $\dot{\vect{r}}_{\text{th}}=\sqrt{2D_t}\,\boldsymbol{\xi}(t)$ is $C_{\text{th}}(\tau) = 4D_t\,\delta(\tau)$ (in two dimensions, the sum over $\delta_{ii}$ contributes a factor of 2, so the total coefficient is $2D_t\times 2 = 4D_t$). Using the symmetric form $\frac{1}{4}\int_{-\infty}^{\infty}$ of the one-sided integral avoids the endpoint-convention ambiguity of the $\delta$ function. Substituting gives

\[
D_{\text{eff}}^{\text{th}} = \frac{1}{4}\int_{-\infty}^{\infty} 4D_t\,\delta(\tau)\,d\tau = D_t .
\]

Adding the two parts yields $\Deff = D_t + v^2/(2D_r)$. This completes the proof.

If the transient term is retained (without applying the long-time approximation $(t-\tau)\to t$), direct integration of $\expect{r^2(t)} = 2\int_0^t (t-\tau)\,C(\tau)\,d\tau$ gives the full time-dependent mean-square displacement:

\begin{equation}\label{eq:msd_transient_supp}
	\expect{r^2(t)} = 4D_t\,t + \frac{2v^2}{D_r}\,t - \frac{2v^2}{D_r^2}\left(1 - e^{-D_r t}\right).
\end{equation}

In the short-time limit ($t\ll D_r^{-1}$), the active contribution $\expect{r^2(t)}_{\text{act}}\simeq v^2 t^2$ corresponds to ballistic motion; in the long-time limit ($t\gg D_r^{-1}$), the exponential term decays and the behavior crosses over to the diffusion law $\expect{r^2(t)}\simeq 4\Deff\,t - 2v^2/D_r^2$, with a ballistic-to-diffusive crossover time of $D_r^{-1}$. Equation~\eqref{eq:msd_transient_supp} can be directly compared with experimental or particle-simulation mean-square displacement (MSD) curves via full-time-range fitting.

\subsection{\texorpdfstring{Coefficient matching for $\beta=2$}{Coefficient matching for beta=2}}\label{sec:s3_4}

This section provides the step-by-step coefficient matching for the $\beta=2$ perturbation expansion used in Section~\ref{sec:beta2} of the main text.

The steady-state equation reads $v = v_0 + \dfrac{\alpha}{v_0}v^2$. Substituting the expansion $v = v^{(0)} + \alpha v^{(1)} + \alpha^2 v^{(2)} + O(\alpha^3)$:

Expanding the squared term on the right-hand side:

\[
v^2 = \left(v^{(0)}\right)^2 + 2\alpha v^{(0)}v^{(1)} + \alpha^2\left[2v^{(0)}v^{(2)} + \left(v^{(1)}\right)^2\right] + O(\alpha^3).
\]

Matching coefficients order by order:

$O(\alpha^0)$: $\quad v^{(0)} = v_0$.

$O(\alpha^1)$: $\quad v^{(1)} = \dfrac{1}{v_0}\left(v^{(0)}\right)^2 = \dfrac{1}{v_0}\cdot v_0^2 = v_0$.

$O(\alpha^2)$: $\quad v^{(2)} = \dfrac{1}{v_0}\cdot 2v^{(0)}v^{(1)} = \dfrac{1}{v_0}\cdot 2v_0\cdot v_0 = 2v_0$.

Substituting back gives $v_- = v_0\left(1 + \alpha + 2\alpha^2 + O(\alpha^3)\right)$, which agrees term by term with the expansion of the exact solution~\eqref{eq:v_beta2_exact} via $\sqrt{1-4u}=1-2u-2u^2-\cdots$ ($u=\alpha$). This completes the proof.

\section{Analysis of the Saturation-Regularized Model}\label{sec:s4}

\subsection{Cubic equation and saddle-node condition}\label{sec:s4_1}

This section provides the step-by-step simplification of the cubic equation and the elimination of the saddle-node conditions for the regularized model (Section~\ref{sec:regularization} of the main text). \textbf{(i) Cubic equation simplification}: For $\beta=2$, the steady-state equation~\eqref{eq:steady_x} reads

\[
s = h + \alpha^*\frac{s^2}{1+s^2}.
\]

Multiplying both sides by $(1+s^2)$:

\[
s(1+s^2) = h(1+s^2) + \alpha^* s^2,
\]

Expanding:

\[
s + s^3 = h + h s^2 + \alpha^* s^2,
\]

Rearranging in descending powers of $s$ and combining the $s^2$ terms into the single coefficient $-(h+\alpha^*)$:

\[
s^3 - (h+\alpha^*)s^2 + s - h = 0.
\]

This is exactly $R(s)=0$ in Eq.~\eqref{eq:cubic_f}.
(The zero set of $R(s)$ coincides with those of the general-$\beta$ residual $G(s)$ of Sec.~\ref{sec:s4_3} and of the simulation-unit residual $R(v)$ of Sec.~\ref{sec:s1_2}: $R(s)=0 \Leftrightarrow G(s)=0$ for real $s$, where $1+s^{2}>0$; and with $v=s/h$, $h^{2}(1+s^{2})\,R(v)=-h\,R(s)$, so the zero set of $R(v)$ coincides as well.)

\textbf{(ii) Elimination of saddle-node conditions}: Saddle-node bifurcation requires the simultaneous satisfaction of

\[
R(s) = s^3 - (h+\alpha^*)s^2 + s - h = 0, \qquad
R'(s) = 3s^2 - 2(h+\alpha^*)s + 1 = 0.
\]

Solving $R'(s)=0$ for the combined parameter:

\[
h+\alpha^* = \frac{3s^2+1}{2s}.
\]

Substituting into the $(h+\alpha^*)s^2$ term in $R(s)$:

\[
R(s) = s^3 - \frac{3s^2+1}{2s}\cdot s^2 + s - h = s^3 - \frac{3s^3+s}{2} + s - h.
\]

Clearing the denominator (multiplying by 2):

\[
2s^3 - 3s^3 - s + 2s - 2h = 0 \quad\Longrightarrow\quad -s^3 + s - 2h = 0,
\]

Rearranging yields the necessary condition for saddle-node bifurcation:

\[
s^3 - s + 2h = 0.
\]

This is exactly the necessary condition for the saddle-node bifurcation used in Section~\ref{sec:regularization} of the main text. This completes the proof.

\subsection{Perturbation and cusp normal form}\label{sec:s4_2}

This section derives the exact parametrization and asymptotic expansion of the regularized $\beta=2$ critical point, as well as the cusp normal form, referenced in Section~\ref{sec:regularization} of the main text.

\subsubsection{Exact Parametrization and Asymptotic Expansion of the Critical Point in the Weak-Saturation Regime}

\textbf{(i) Exact parametrization}: Combining the saddle-node conditions $R(s)=0$ and $R'(s)=0$, rearranging and substituting the elimination result from Sec.~\ref{sec:s4_1} yields

\[
h = \frac{s-s^3}{2}, \qquad \alpha^* = \frac{(1+s^2)^2}{2s}.
\]

For $\beta=2$, $\alpha^* = \alpha h^{-1} = \alpha/h$, so $\alpha = \alpha^* h$. Substituting this into the above gives the exact parametrization of the critical point (i.e., Eq.~\eqref{eq:alphac_regime_c} in the main text):

\[
\alpha_c(s) = \frac{(1+s^2)^2(1-s^2)}{4}, \qquad v_{\text{sat}}(s) = \frac{2 v_0}{s-s^3}, \qquad s\in\left(0,\tfrac{1}{\sqrt{3}}\right].
\]

Differentiation gives $d\alpha_c/ds \propto 2s(1-2s^2-3s^4) \geq 0$ (equality holds only at $s=1/\sqrt{3}$), so $\alpha_c$ increases monotonically with $s$ and decreases monotonically with $v_{\text{sat}}$, with range $\left(1/4,\; 8/27\right]$.

\textbf{(ii) Determination of physical branches}: The saddle-node condition $s^3-s+2h=0$ has two positive roots $s_1 < 1/\sqrt{3} < s_2$ for $h<1/(3\sqrt{3})$.

The $s_1$ branch is the annihilation point of the branch evolving continuously from the physical low-speed steady state at $\alpha=0$ ($s\simeq h$) and the intermediate unstable branch, corresponding to the physical critical point; the $s_2$ branch ($s_2 = 1-h-\tfrac32 h^2+O(h^3)$, corresponding to $\alpha^*\simeq 2$) is the creation point of a pair of new steady states near high saturation speeds, and does not destroy the existence of the physical low-speed branch.

The following asymptotic expansion focuses on the $s_1$ branch.

\textbf{(iii) Asymptotic expansion}: The weak-saturation regime ($v_{\text{sat}} \gg 3\sqrt{3} v_0$) corresponds to $h \equiv v_0 / v_{\text{sat}} \ll 1$. We perform a small-parameter expansion for the $s_1$ branch:

\[
s_1 = 2h + 8h^3 + O(h^5)
\]

(Verification: substituting into $s^3-s+2h$, the $O(h)$ terms cancel, and the $O(h^3)$ terms vanish as $8h^3-8h^3=0$.) The expansion base point is taken as the small-root branch $s_1\sim2h\to0$ (rather than the $s\to1$ branch).

Expanding the exact parametrization result (using $s_1^2 = 4h^2 + 32h^4 + O(h^6)$, and noting that the series contains only even powers of $h$):

\begin{equation}
	\alpha_c(v_{\text{sat}}) = \frac{1}{4}\left(1 + 4h^2 + O(h^4)\right) = \frac{1}{4}\left(1 + \frac{4 v_0^2}{v_{\text{sat}}^2} + O\left(\frac{1}{v_{\text{sat}}^4}\right)\right).
\end{equation}

As the saturation speed increases, the critical point approaches the unsaturated model value $1/4$ monotonically from above. The leading-order correction is of order $v_{\text{sat}}^{-2}$ with a positive sign (saturation raises the threshold), consistent with physical intuition: saturation suppresses mobility growth in the high-speed regime, and slightly stronger nonlinearity is required to trigger bifurcation.

\subsubsection{Cusp Catastrophe Normal Form at the Critical Saturation Point}

Near the critical saturation point $v_{\text{sat}}=3\sqrt{3} v_0$, the cubic equation satisfies $R(s)=0$, $R'(s)=0$, and $R''(s)=0$ simultaneously, corresponding to the degenerate critical point of the cusp catastrophe ($s_c=1/\sqrt{3}$, $h=1/(3\sqrt{3})$, $\alpha^*=8/(3\sqrt{3})$).

Let $u=s-s_c$, $\Delta h=h-1/(3\sqrt{3})$, $\Delta\alpha^*=\alpha^*-8/(3\sqrt{3})$. Taylor expanding $R(s)$ around this point and retaining the leading-order balance $u\sim|\Delta|^{1/3}$ yields the cusp normal form:

\[
u^3 - \frac{2\sqrt{3}}{3}\,(\Delta\alpha^*+\Delta h)\,u + p \cdot \Delta h + q \cdot \Delta\alpha^* = 0, \qquad p=-\frac{4}{3},\quad q=-\frac{1}{3}.
\]

This is the normal form of the cusp catastrophe, with the corresponding scaling laws:

\begin{equation}
	\Delta u \sim |\Delta\alpha^*|^{1/3}, \qquad \frac{d\Deff}{d\alpha} \sim |\Delta\alpha^*|^{-2/3}, \qquad \tau_{\text{rel}} \sim |\Delta\alpha^*|^{-2/3}.
\end{equation}

Since $2/3 > 1/2$, the divergence of the effective diffusion derivative $d\Deff/d\alpha$ and relaxation time $\tau_{\text{rel}}$ at the cusp ($|\Delta\alpha^*|^{-2/3}$) are stronger than those of the standard saddle-node bifurcation ($|\Delta\alpha|^{-1/2}$), while the convergence of the speed deviation $\Delta u\sim|\Delta\alpha^*|^{1/3}$ is slower than the $|\Delta\alpha|^{1/2}$ of the saddle node. This is consistent with the universal scaling behavior of the cusp catastrophe as a higher-order degenerate point: Regime B is the only degenerate parameter point in the phase diagram satisfying $R=R'=R''=0$.

\subsection{\texorpdfstring{Completeness for $0<\beta<1$}{Completeness for 0<beta<1}}\label{sec:s4_3}

This section provides the rigorous proof of the unique stability theorem for $0<\beta<1$ stated in Section~\ref{sec:reg_completeness} of the main text.

For any $0<\beta<1$, the regularized steady-state equation~\eqref{eq:steady_x} is written as $G(s)\equiv h+\alpha^*s^\beta/(1+s^\beta)-s=0$ (the residual function is denoted $G$ to distinguish it from the iterative map $g(v)=\mu(v)F_0$ in Sec.~\ref{sec:s4_4}), with derivative

\[
G'(s) = \alpha^*\beta\,\frac{s^{\beta-1}}{(1+s^\beta)^2} - 1.
\]

The extremum condition $(\beta-1)=(\beta+1)s^\beta$ for the factor $s^{\beta-1}/(1+s^\beta)^2$ has no positive solution for $0<\beta<1$, so this factor strictly decreases from $+\infty$ to $0$ for $s>0$,

and $G'(s)$ accordingly strictly decreases from $+\infty$ to $-1$: $G(s)$ has exactly one maximum.

Together with the boundary values $G(0)=h>0$ and $G(+\infty)=-\infty$, this implies that the equation has exactly one positive root, which lies on the descending branch ($G'<0$) and is always stable.

The above argument assumes $\alpha^*>0$; for $\alpha^*=0$, $G(s)=h-s$ reduces to linear form, with a unique stable positive root $s=h$; for $\alpha^*<0$, $G'(s)<-1<0$ always holds, and the positive root remains unique and always stable.

Therefore, no bifurcation or singularity exists in the regularized model for the $0<\beta<1$ interval, and regularization only introduces quantitative corrections.

\subsection{Quasi-steady dynamics and hysteresis}\label{sec:s4_4}

All numerical verifications supporting the main text employ two internal levels: the frozen-mobility scheme (S1), where the mobility is fixed at the analytical steady-state value $\mu(v_s)$ to verify closed-form results, and the quasi-steady scheme (S2), where the mobility is dynamically updated with the drift speed via the self-consistent map to verify dynamical accessibility, branch selection, stability criterion, and critical slowing down. The two levels serve as mutual cross-checks.

The verification boundaries of the two levels must be clarified: S1 freezes the mobility at the analytical steady-state value and verifies the self-consistency between closed-form solutions and standard ABP identities, which does not constitute a test of the self-consistent feedback loop itself; S2 updates the mobility step by step and verifies the convergence and selection properties of the self-consistent fixed-point iteration. Its mobility follows the time-averaged drift speed rather than the instantaneous fluctuating speed, and does not include the dynamic coupling effect of fluctuation feedback---the verification of this effect is left for future work.

(S1 and S2 label the simulation verification levels used in Sec.~\ref{sec:s3_1} and in this section; they are protocol labels rather than section numbers, and are unrelated to the approximation labels (A1)--(A6) in Section~\ref{sec:s1_2}.)

\subsubsection{Equivalence of the Dynamical Scheme and the Stability Criterion}

The S2 scheme performs one predictor--corrector step per time step: from the current drift speed $v_n$, predict $\mu_{\text{pre}}=\mu(v_n)$ and $v_{\text{pre}}=\mu_{\text{pre}}F_0$, then correct to obtain $\mu_{\text{cor}}=\mu(v_{\text{pre}})$ and $v_{n+1}=\mu_{\text{cor}}F_0$. The position is then advanced according to the full Langevin equation: $\vect{r}_{n+1}=\vect{r}_n+v_{n+1}\hat{\vect{n}}(\theta_n)\,\delta t+\sqrt{2D_t\,\delta t}\,\boldsymbol{\eta}_n$.

That is, each step applies one composite map $g\circ g$ to the iterative map $g(v)=\mu(v)F_0$; its stability boundary $|(g\circ g)'(v_s)|=|g'(v_s)|^2<1$ and the two main-text criteria $|g'(v_s)|<1$ and $f'(x_s)<0$ are strictly equivalent (Section~\ref{sec:universal_classification}).

Orientational diffusion and translational noise are fully retained, and only the feedback variable is the deterministic drift speed---according to the statement of mathematical rigor in Sec.~\ref{sec:s1_2} (restated from Section~\ref{sec:model} of the main text), the coarse-grained speed is part of the definition of the model, not an approximation.

Random numbers are generated by the per-particle independent SplitMix64 scheme (same as S1, results are independent of the number of parallel threads); simulation parameters match the S1 production configuration item by item: $N_p=10^4$, $T=1000$ ($T=3000$ for near-critical groups), $\delta t=10^{-3}$, $\text{Pe}=10$, seed 42.

The drift speed $v_n$ is recorded step by step (the dynamics is a deterministic map, identical for every particle, so a single-particle record contains all relaxation information).

If $v_n$ exceeds the divergence ceiling $v_{\text{ceiling}}=10^4$, the dynamics is declared to have run away and the runaway time $t_{\text{div}}$ is recorded (the $\Deff$ at this point is marked as invalid, no fitting performed).

\subsubsection{S1/S2 Equivalence Cross-Validation}

At the 39 grid points that fully coincide with the S1 production batches (17 points for unregularized $\beta=2$, 8 points for $\beta=1$ pole approach, 4 points for $\beta=2$ regularized jump, 5 points for $\beta=1/2$ closed-form solution, 5 points for $\beta=1$ regularized rounding), the maximum relative deviation of $\Deff$ extracted by the two codes is $1.94\%$ (maximum at $\beta=1,\,\alpha=0.995$; the two levels differ in simulation duration and fit window, so this deviation reflects extraction-protocol differences rather than a combination of independent statistical errors).

For normally converged points with $v_{\text{init}}=1.0$ and a finite analytical steady state (100 run records, 95 unique parameter points $(\alpha,\,1/h)$, pooling the S2 main line, appendix controls, and the $1/h=100$ window supplement), the maximum absolute deviation of the final drift speed $v_{\text{end}}$ from the analytical steady state $v_s$ is $5.7\times10^{-11}$ (maximum at $\beta=1$, $\alpha=0.999$; numerical convergence precision, controlled by iteration tolerance and accumulated floating-point rounding), and the analytical steady-state solvers of the two codes are bit-for-bit identical.

This directly demonstrates that the steady-state self-consistent solutions in the main text are not only algebraic fixed points, but also the actual destinations of dynamical relaxation.

\subsubsection{Branch Selection, Bistability, and Hysteresis Loop}

In the unregularized $\beta=2$ model, starting from the trivial initial value $v_0$, the dynamics spontaneously converges to the physical small root over the full interval $\alpha\in[-0.5,\,0.247]$ (17/17 points, consistent within numerical convergence precision), and avoids the unphysical large root without exception. The physical solution selection rule in the main text is thus dynamically confirmed.

The full hysteresis loop of the regularized model at $v_{\text{sat}}=10\,v_0$ (Regime C; 13 $\alpha$ values, one scan in each direction) yields: sweeping upward along the lower branch, the system jumps to the upper branch after $\alpha$ exceeds $0.260$ (the theoretical $\alpha_c=0.2604$ is dynamically bracketed within a window of width $5\times10^{-4}$); sweeping downward along the upper branch, the system remains on the upper branch at $\alpha=0.18$ and falls back to the lower branch at $\alpha=0.17$ (theoretical $\alpha_{\text{sn}}\approx0.179$); At 9 $\alpha$ points within the bistable window, two initial values converge to the two branches respectively; the maximum absolute deviation of the 11 upper-branch points (9 dual-initial-value points inside the bistable window and two single-initial-value points above the window at $\alpha=0.27,\,0.28$) from the analytical large root is at most $3\times10^{-14}$. Initial-value-dependent branch selection is a phenomenon impossible in principle for the S1 frozen scheme, and can only be demonstrated at the S2 level.

\begin{figure}[!htb]
	\centering
	\includegraphics[width=0.75\columnwidth]{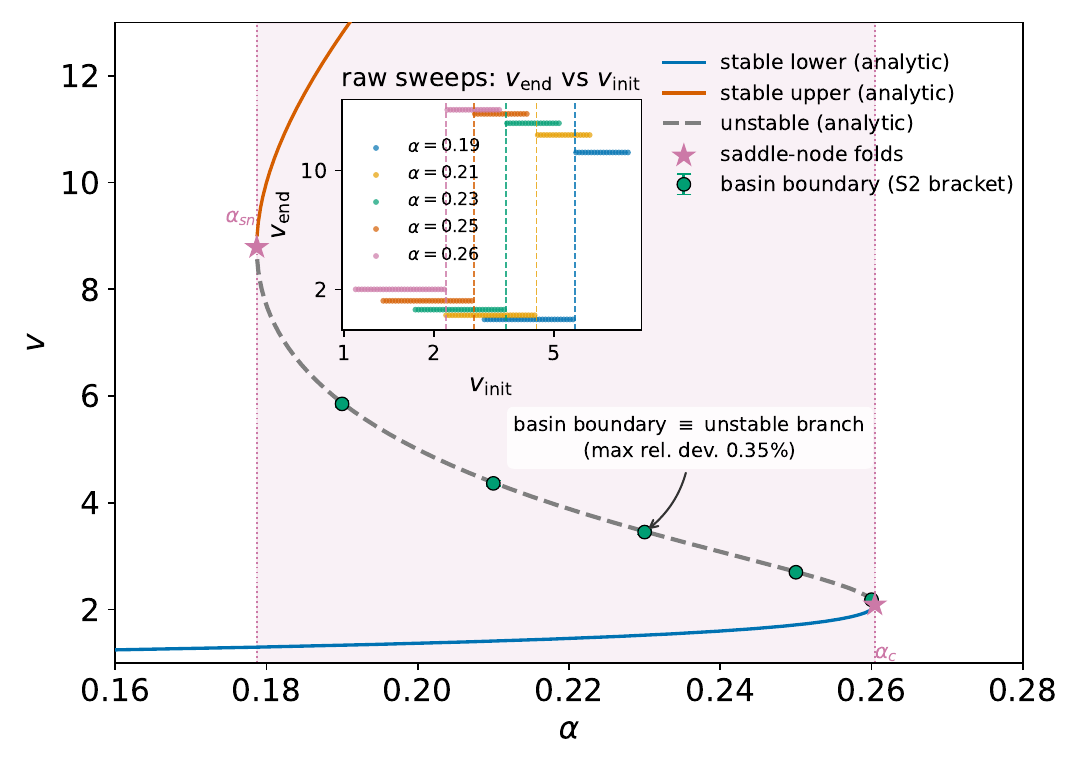}
	\caption{Direct verification that the basin boundary coincides with the unstable branch, at $v_{\text{sat}}=10v_0$. The vertical axis is the state variable $v$: solid curves are the analytical stable branches $v_s(\alpha)$; the gray dashed curve is the analytical unstable branch; green capped brackets are the basin boundary extracted from $v_{\mathrm{init}}$ sweeps (240 points over 5 values of $\alpha$; each bracket marks the unique jump interval, with midpoint $\pm$ half-width carrying interval semantics rather than statistical error). The measured brackets coincide with the analytical unstable branch point by point, with a maximum relative deviation of $0.35\%$. Axis convention: the branch curves take steady-state values $v_s$ while the basin brackets are measured in initial-condition space; both share the same state-variable axis, and their numerical coincidence is precisely the proposition of this figure. Inset: raw sweep curve of $v_{\mathrm{end}}$ versus $v_{\mathrm{init}}$, showing the step structure. Pink shading: bistable window; stars: fold points; vertical dotted lines: $\alpha_{\mathrm{sn}}$ and $\alpha_c$. Complementary to the hysteresis loop in Fig.~\ref{fig:phase_diagram_hysteresis}(b) of the main text.}
	\label{fig:basin_boundary}
\end{figure}

The full plot of the above hysteresis loop is shown in Fig.~\ref{fig:phase_diagram_hysteresis}(b) of the main text. The basin boundary extracted from $v_{\mathrm{init}}$ sweeps coincides with the analytical unstable branch point by point, as shown in Fig.~\ref{fig:basin_boundary}.

\subsubsection{Regime A Negative Control and Cusp Bracketing: Dynamical Confirmation of No Bifurcation}\label{app:regA_cusp}

Completeness of dynamical verification requires positive confirmation rather than ``not found'' for the ``no bifurcation'' region. Regime A of the regularized model ($v_{\text{sat}}/v_0<3\sqrt{3}$, i.e., $h>1/(3\sqrt{3})$) is theoretically predicted to have no saddle-node bifurcation and a unique stable root. Simulations are run at 12 parameter points: four representative saturation strengths $v_{\text{sat}}/v_0=2,3,4,5$, each at three values of the nonlinearity strength $\alpha\in\{0.20,0.26,0.30\}$ straddling the bare saddle-node value $1/4$. Each point is simulated from two extreme initial values, $v_{\text{init}}=1.0$ and $v_{\text{init}}=50.0$ (24 simulations in total).

In all 24 simulations, the final speeds from the two initial values are completely identical (maximum relative deviation $7.5\times10^{-15}$, close to the double-precision floating-point rounding floor), and both equal the unique real root of the regularized cubic equation (maximum relative deviation $8.2\times10^{-15}$).

The two-initial-value coalescence criterion $|\Delta v_{\text{end}}|/v_s<10^{-8}$ is satisfied over the full interval, which actively rules out hidden hysteresis windows undetectable by single-initial-value scans---the ``no bifurcation'' property of Regime A is thus dynamically confirmed.

Two-sided bracketing at the cusp boundary further pins down the bifurcation annihilation position: below the cusp $(3\sqrt{3},\,8/27)$ at $v_{\text{sat}}=5.0\,v_0$, $\alpha=0.29$ (Regime A side), the two extreme initial values coalesce at the unique root $v_s=2.0000$; above the cusp at $v_{\text{sat}}=5.4\,v_0$, $\alpha=0.290669$ (Regime C side, theoretical bistable window $[\alpha_{\text{sn}},\alpha_c]=[0.289781,\,0.291557]$ with width only $1.78\times10^{-3}$), $v_{\text{init}}=1.0$ converges to the lower branch $v=2.339177$ and $v_{\text{init}}=50.0$ converges to the upper branch $v=4.085385$, consistent with the two stable saddle-node roots $2.339177$/$4.085385$ to within $10^{-6}$ precision.

The bistable window, whose width is only $0.6\%$ of the critical value, is clearly resolved by the dynamics, confirming that the bifurcation annihilates continuously at the cusp.

Note that the cusp (Regime B) itself is an isolated boundary point of measure zero, and its dynamical significance lies entirely in the continuous closing of the window width. The above two-sided bracketing thus constitutes indirect dynamical evidence for Regime B. It is neither necessary nor possible to perform direct verification at the critical point with an exponential convergence criterion (the fixed point there is non-hyperbolic, and relaxation follows a power-law approach).

\subsubsection{\texorpdfstring{Critical Slowing Down: Two-Sided $\varepsilon^{-1/2}$ Scaling on the Stable and Unstable Sides}{Critical Slowing Down: Two-Sided 1/sqrt(epsilon) Scaling on the Stable and Unstable Sides}}

Let $\varepsilon=\alpha_c-\alpha$. Expanding the map around the critical point $(\alpha_c,v_c)=(1/4,\,2)$ in the near-critical region (simulation units in this work: $v_0=\mu_0=F_0=D_r=1$) and defining $u=2-v$, we find that the single-step increment is $g(v)-v=u^2/4-4\varepsilon+O(\varepsilon u)$, and the composite map (the predictor--corrector step of the S2 scheme, i.e., one application of $g\circ g$ per time step) advances per step as

\[
\frac{du}{dn} = 8\varepsilon - \frac{u^2}{2},
\]

which is the standard normal form of the saddle-node bifurcation.

It yields two testable zero-free-parameter predictions: (i) the bottleneck traversal time of relaxation diverges as $\tau\propto\varepsilon^{-1/2}$; (ii) relaxation curves collapse onto the master curve $y(\sigma)=4\coth\!\big(2(\sigma+\sigma_0)\big)-4$ under universal rescaling $y=\text{dev}/\sqrt{\varepsilon}$, $\sigma=\sqrt{\varepsilon}\,(t-t_{\text{ref}})/\delta t$ ($\text{dev}=v_s-v(t)$). The reference time $t_{\text{ref}}$ is defined for each relaxation curve as the time at which the absolute deviation $|\text{dev}|$ crosses the reference level $4\sqrt{\varepsilon}$ (the same crossing-time convention as the threshold window used for $\tau_{\text{bottle}}$).

Measured results: the stable-side bottleneck traversal time (threshold window $8\sqrt{\varepsilon}\to2\sqrt{\varepsilon}$, defined as the difference between the entry and exit times when the absolute deviation $|\text{dev}|$ crosses this window; initial value of each relaxation curve is $v_{\text{init}}=v_0$, i.e., the initial $\text{dev}$ is $v_s-v_0$) is fitted over $\varepsilon\in[10^{-4},\,2\times10^{-3}]$ to give $\tau_{\text{bottle}}\propto\varepsilon^{-0.526}$ ($R^2=0.9998$); 7 relaxation curves (spanning about 1.3 orders of magnitude in $\varepsilon$) collapse onto the above zero-parameter analytical master curve under the universal rescaling. On the unstable side ($\alpha>\alpha_c$, steady state annihilated), the runaway precursor time satisfies $t_{\text{div}}\propto(\alpha-\alpha_c)^{-0.502}$ (6 points, $R^2=0.9996$). The same scaling law holds simultaneously on both sides of the bifurcation, constituting complete dynamical evidence for the saddle-node universality class. The full plot of the above relaxation curve collapse and two-sided scaling verification is shown in Fig.~\ref{fig:scaling_collapse} of the main text.

\subsubsection{Dynamical Signatures of Two Instability Modes}

Steady-state annihilation at $\beta=2$ and pole divergence at $\beta=1$ show completely distinct dynamical features.

Pole case: runaway occurs exactly at $\alpha=1$ with linear growth $v_n\simeq2 v_0\,n$; the theoretical runaway time is $t_{\text{div}}=v_{\text{ceiling}}/(2v_0)\cdot\delta t=5.000$, and the measured value is $4.999$. Above the pole ($\alpha>1$), it transitions to exponential runaway, with $t_{\text{div}}=\delta t\,\ln(v_{\text{ceiling}}/v_{\text{eff}})/(2\ln\alpha)$, where the effective initial value $v_{\text{eff}}=v_0/(\alpha-1)+v_{\text{init}}$ (inferred backward from the linearized runaway segment). The logarithmic factors inferred from four points vary monotonically and smoothly with the parameter.

As a control, regularization at $v_{\text{sat}}=5\,v_0$ rounds the pole into a smooth peak (5 points agree with the analytical quadratic root within convergence precision); all members of the $\beta=1/2$ class (including negative coupling $\alpha=-0.5$ and the strongly nonlinear end $\alpha=50$, $v\simeq2502\,v_0$) converge cleanly to the closed-form solution, confirming that the weak-feedback class is algebraic and always stable.

In summary, the quasi-steady (S2) dynamical verification confirms the theoretical predictions on every aspect tested: steady-state self-consistent solutions are dynamically accessible and select branches according to the main-text criteria, bistable windows exhibit hysteresis loops, critical slowing down obeys two-sided $\varepsilon^{-1/2}$ scaling, and instability modes each have distinct quantitative signatures. S1 and S2 constitute two internal verification levels of analytical self-consistency.

(Simulation codes and analysis scripts will be publicly archived on Zenodo upon submission, with the DOI provided with the manuscript.)

\begin{figure}[!htb]
	\centering
	\includegraphics[width=0.98\columnwidth]{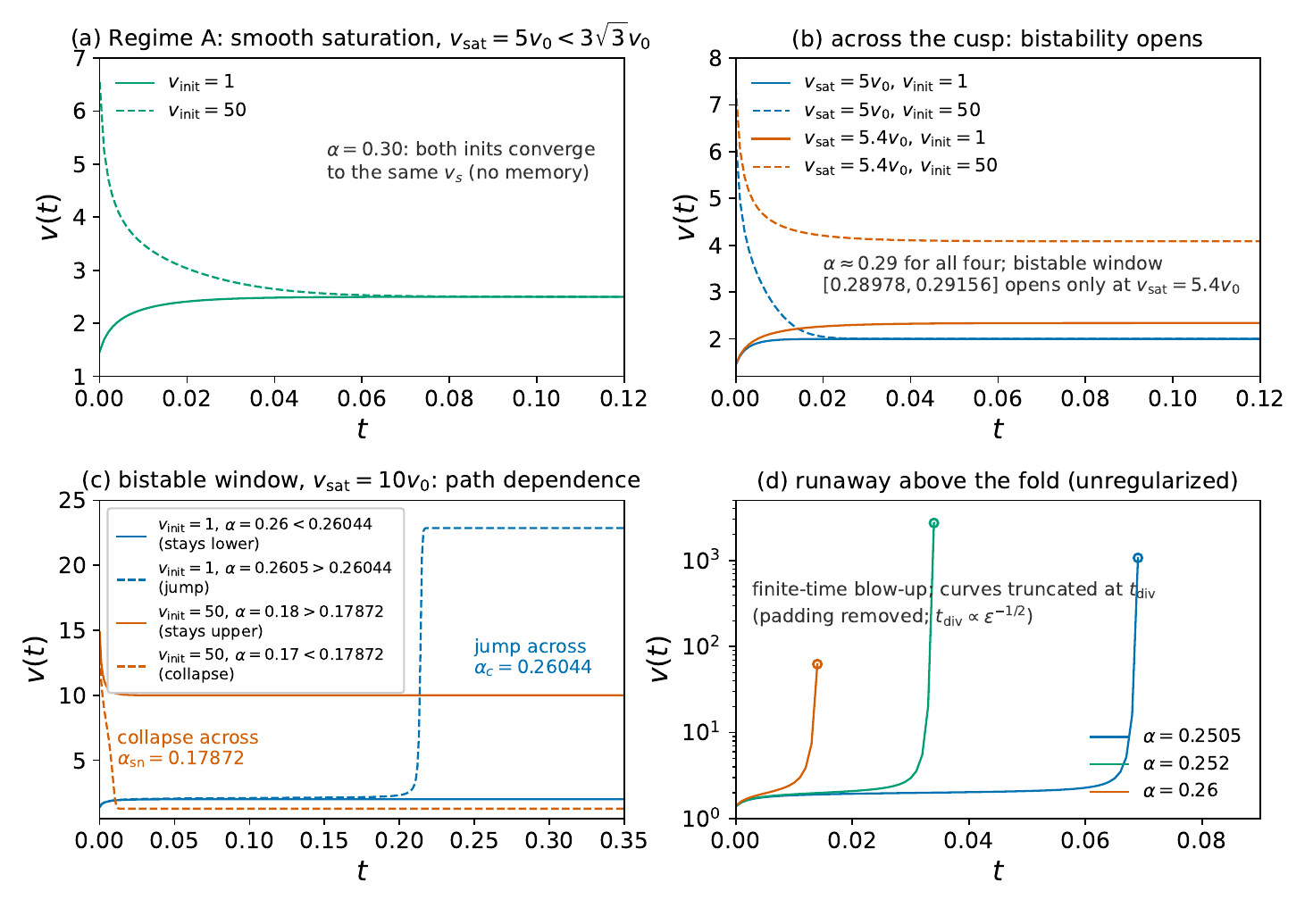}
	\caption{Representative relaxation dynamics $v(t)$ (scheme S2; 13 trajectories).
		(a) Regime A smooth saturation ($v_{\text{sat}}=5v_0<3\sqrt{3}\,v_0$, $\alpha=0.30$): two initial conditions converge to the same $v_s$---no memory.
		(b) Crossing the cusp at $\alpha\simeq0.29$: at $v_{\text{sat}}=5.0\,v_0$ the two initial conditions share the same endpoint, whereas at $v_{\text{sat}}=5.4\,v_0$ (just past the cusp, bistable window $[\alpha_{\mathrm{sn}},\alpha_c]=[0.28978,\,0.29156]$ open) they split onto the lower ($v_{\mathrm{init}}=1$) and upper ($v_{\mathrm{init}}=50$) branches.
		(c) Path dependence inside the bistable window at $v_{\text{sat}}=10v_0$: with $v_{\mathrm{init}}=1$, $\alpha=0.26$ remains on the lower branch while $\alpha=0.2605$ jumps to the upper branch after ghost-state lingering; with $v_{\mathrm{init}}=50$, $\alpha=0.18$ remains on the upper branch while $\alpha=0.17$ collapses to the lower branch.
		(d) Runaway of the unregularized model for $\alpha$ above its own saddle node $\alpha_c=0.25$ (distinct from the $v_{\text{sat}}=10v_0$ fold $0.2604$ labeled in panel (c)): finite-time blow-up, truncated at the divergence time $t_{\mathrm{div}}$ (open circles; integration stops upon divergence detection and the padded tail is removed by explicit protocol); $t_{\mathrm{div}}\propto\varepsilon^{-1/2}$ (scaling: inset of Fig.~\ref{fig:scaling_collapse}).}
	\label{fig:relaxation_trajectories}
\end{figure}

Representative relaxation trajectories underlying these tests are shown in Fig.~\ref{fig:relaxation_trajectories}.

\section{Fitting Protocols and Experimental Requirements}\label{sec:s5}

\subsection{Fitting protocols and experimental requirements}\label{sec:s5_1}

This section details the experimental protocols for the three predictions (Section~\ref{sec:predictions} of the main text).

The coupling strength $\alpha$ must be calculated from independently measured parameters according to the conversion relations in Section~\ref{sec:param_mapping} of the main text (the $O(1)$ uncertainty in $C_\gamma$ affects the absolute calibration of $\alpha$, but does not enter the scaling exponent); the amplitude, background subtraction, fitting window, and statistical uncertainty should be reported separately in accordance with the fitting protocol.

In the activity-dominated regime with $\text{Pe}\gg1$ (approximation A3 in Section~\ref{sec:s1_2} gives an adiabatic approximation error on the order of $1\%$ at $\text{Pe}=10$, which decreases as $\text{Pe}^{-2}$), and when the fitting window is far from both the saturation crossover and the strong-feedback critical region, the broadening of the scaling behavior by thermal noise is estimated to be of order $\text{Pe}^{-2}$, and this law can be clearly observed; $\text{Pe}$, the fitting window, and the statistical uncertainty should be reported together in experiments.

The test protocols and experimental requirements of the three predictions are summarized in Table~\ref{tab:test_path}.

\begin{table}[!htb]
	\caption{Test protocols for the three predictions at a glance.}\label{tab:test_path}
	\begin{ruledtabular}
		\footnotesize
		\begin{tabular}{p{3.2cm}p{3.4cm}p{4.2cm}p{2.6cm}}
			\textbf{Prediction} & \textbf{Observable} & \textbf{Test protocol and main premises} & \textbf{Experimental requirements} \\
			\colrule
			Prediction 1: Diffusion-enhancement scaling law & $\Deff$--$\alpha$ scaling exponent $2/n$ & Conventional shear-thinning fluid, concentration series scan; $n$ measured independently by rheometer; premises: A1, $\text{Pe}\gg1$, fitting window constraints & low (the $\beta=1/2$ example suffices) \\
			\addlinespace
			Prediction 2: High-shear growth crossover & Power-law to quadratic growth crossover, intersection estimate of $v_{\text{sat}}$ & Diffusion measurement in high-speed regime; premises: A1, independent calibration of $C_\gamma$ & medium \\
			\addlinespace
			Prediction 3 (theoretical corollary): Instability threshold and critical slowing down & Instability position, $\varepsilon^{-1/2}$ slowing & Depends on availability of $\beta>1$ systems; feedback strength scan, perturbation-recovery experiments & high \\
		\end{tabular}
	\end{ruledtabular}
\end{table}

\section{Rheometric-Input Sensitivity of the Sedimentation Comparison}\label{sec:s6}
This section documents the data sources, the zero-parameter protocol, and the
rheometric-input sensitivity analysis behind the comparison presented in
Sec.~VI of the main text (Table~\ref{tab:mrokowska}).

\subsection{Data sources and zero-parameter protocol}\label{sec:s6_1}
All inputs of the comparison are published quantities; none is fitted. The
driving force is the buoyancy-corrected weight, $F=\Delta\rho\,g\,\pi d^3/6$,
with the sphere diameter and density contrast taken from
Ref.~\cite{mrokowska2019viscoelastic}; the steady speed follows from the
creeping-flow balance
\begin{equation}\label{eq:s6_balance}
	F = 6\pi a\,U\,\eta(\dot\gamma), \qquad \dot\gamma = C_\gamma\,\frac{U}{a},
	\qquad a=\frac{d}{2},
\end{equation}
solved self-consistently for $U$ at fixed $F$. The rheometric input is the
Cross fit
\begin{equation}\label{eq:s6_cross}
	\eta(\dot\gamma)=\eta_\infty+\frac{\eta_0-\eta_\infty}{1+(B\dot\gamma)^{p}},
\end{equation}
with $(\eta_0,\eta_\infty,p,B)$ quoted from Table T1 of the Supplement of
Ref.~\cite{mrokowska2019viscoelastic}, and the measured velocities from the
published exponential fit $U(C)=A\,e^{bC}$ (Table T2 of the same Supplement).
Following Sec.~\ref{sec:s1_1}, the Cross rate constant is identified with the
feedback exponent, $\beta=p$ (the power-law window of Eq.~\eqref{eq:s6_cross}
has $n=1-p$). The prefactor $C_\gamma$ of Eq.~\eqref{eq:shear_scaling} is
the only $O(1)$ uncertainty; the comparison brackets it by the two
shear-rate conventions employed in Ref.~\cite{mrokowska2019viscoelastic}
itself, $\dot\gamma=2U/d$ ($C_\gamma=1$) and $\dot\gamma=U/d$
($C_\gamma=1/2$). At the lowest concentration the modified Reynolds number
exceeds unity (gray symbols in Fig.~S4 of the Supplement of
Ref.~\cite{mrokowska2019viscoelastic}), and the creeping-flow balance is
approximate there (dagger in Table~\ref{tab:mrokowska}).

\subsection{Two rheometric pathways and interpretation}\label{sec:s6_2}
The published Cross fit is not the only possible rheometric input: the raw
flow curves of the underlying openly available dataset (Mendeley Data,
version~4, doi:10.17632/ntgfb38k69.4)~\cite{mrokowska2023dataset} allow a
fit-free interpolation pathway. At $C=1.0$~g/L (the concentration used for
this check), the two pathways differ already at the input level: the
zero-shear plateau of the raw curve is $\eta_0\simeq1.10$~Pa\,s, about
$14\%$ below the published fit value $1.276$~Pa\,s, and at the working
shear rate $\dot\gamma=2U/d\simeq2.24$~s$^{-1}$ the raw-curve viscosity
($\simeq0.144$~Pa\,s) is about $36\%$ below the Cross-fit value
($\simeq0.225$~Pa\,s). In the power-law window the steady speed responds to
the local viscosity as $U\propto\eta(\dot\gamma)^{-1/(1-\beta)}$
(exponent $\simeq3$ at $\beta=0.672$), so this sub-2$\times$ viscosity
discrepancy is amplified into a factor-level velocity discrepancy: the
raw-curve pathway overshoots the measured velocity by factors $2.5$ and
$7.0$ for $C_\gamma=1/2$ and $1$, respectively, compared with the factors
$0.96$ and $2.17$ of the published-fit pathway
(Table~\ref{tab:mrokowska}).

Three observations complete the assessment. (i) Both pathways overshoot in
the same direction (prediction above measurement), consistent with the
neglected viscoelastic extensional drag---the same experiments observe a
negative wake, i.e., extended downstream polymer deformation behind the
settling sphere. (ii) This amplification is itself a physical prediction of
the framework: the velocity is exponentially sensitive to the high-shear
viscosity tail, so $O(1)$ rheometric uncertainties translate into
factor-level velocity uncertainties; percent-level agreement is neither
expected nor claimed. (iii) The conclusions quoted in the main text are
pathway-independent: all six concentrations have $\beta<1$, $\beta=1/2$ is
realized at $C\approx0.5$~g/L, and the velocity enhancement over the
zero-shear Stokes prediction (factors $3.4$--$10.3$) involves no shear-rate
convention at all. The comparison therefore supports the mechanism and its
$O(1)$ accuracy, not a quantitative calibration of $C_\gamma$. The
extraction protocol and the self-consistent solver are provided in the
replication package.

\bibliography{refs,zenodo}

\end{document}